\documentclass[sigconf, 9pt]{acmart}

\copyrightyear{2027}\acmYear{2027}
\setcopyright{cc}
\setcctype{by}
\acmConference[SenSys '27]{ACM/IEEE International Conference on Embedded Artificial Intelligence and Sensing Systems}{May 17-20, 2027}{Boulder, CO, USA}
\acmBooktitle{ACM/IEEE International Conference on Embedded Artificial Intelligence and Sensing Systems (SenSys '27), May 17-20, 2027, Boulder, CO, USA}
\acmDOI{10.1145/3862575.3862831}
\acmISBN{979-8-4007-3124-2/2027/05}

\AtBeginDocument{%
  }
\usepackage{multirow}
\usepackage{booktabs} %
\usepackage{adjustbox} %
\usepackage{subcaption}
\usepackage{bm}
\usepackage{doi}
\usepackage{array}
\usepackage{graphicx}
\usepackage{amsmath}
\usepackage{tikz}
\usepackage{pgfplots}
\usepackage{diagbox}
\usepackage{hyperref}
\usepackage{xcolor}
\pgfplotsset{compat=1.18}
\usetikzlibrary{shapes.geometric, backgrounds, arrows.meta, matrix}
\newcolumntype{C}[1]{>{\centering\arraybackslash}m{#1}}

\definecolor{colorClinical}{HTML}{29475B}
\definecolor{colorConsumer}{HTML}{48832E}
\definecolor{colorAcademic}{HTML}{A42B17}



\pgfplotsset{
    /pgfplots/base solid scatter/.style={
        only marks,
        mark=*,
        mark size=5pt,
    },
    /pgfplots/base dashed scatter/.style={
        only marks,
        mark=o,
        mark size=5pt,
        densely dashed,
        thick,
    },
    /pgfplots/scatter ours/.style={
        base solid scatter,
        mark size=3pt, %
    },
    /pgfplots/scatter VO2max/.style={
        base dashed scatter,
        mark size=3pt, %
    },
    /pgfplots/scatter clinical/.style={
        base solid scatter,
        mark size=3pt, %
    },
    /pgfplots/scatter strap-on/.style={
        base solid scatter,
        mark size=3pt, %
    },
    /pgfplots/scatter VO2/.style={
        base solid scatter,
        mark size=3pt, %
    },
    /pgfplots/scatter cots/.style={
        base dashed scatter, %
        mark size=3pt, %
    },
}

\begin{document}

\title{VO$\mathbf{_2}$ptic: Continuous V$\mathbf{O_2}$ Monitoring via Wearable Multispectral Optical Sensing}

\author{Yuxuan Liu}
\affiliation{%
  \institution{The University of Virginia}
  \city{Charlottesville}
  \state{VA}
  \country{USA}}
\email{abn7ya@virginia.edu}

\author{Haoran Zhang}
\affiliation{%
  \institution{The University of Virginia}
  \city{Charlottesville}
  \state{VA}
  \country{USA}}
\email{hz7fs@virginia.edu}

\author{Patricia D. Flores}
\affiliation{%
  \institution{The University of Virginia}
  \city{Charlottesville}
  \state{VA}
  \country{USA}}
\email{sjy7da@virginia.edu}

\author{Emily E. Grammer}
\affiliation{%
  \institution{The University of Virginia}
  \city{Charlottesville}
  \state{VA}
  \country{USA}}
\email{erk9nk@virginia.edu}

\author{Macy E. Stahl}
\affiliation{%
  \institution{The University of Virginia}
  \city{Charlottesville}
  \state{VA}
  \country{USA}}
\email{mes4hm@virginia.edu}

\author{Arthur L. Weltman}
\affiliation{%
  \institution{The University of Virginia}
  \city{Charlottesville}
  \state{VA}
  \country{USA}}
\email{alw2v@virginia.edu}

\author{Jason D. Allen}
\affiliation{%
  \institution{The University of Virginia}
  \city{Charlottesville}
  \state{VA}
  \country{USA}}
\email{ja6af@virginia.edu}

\author{Amanda Watson}
\correspondingauthor
\affiliation{%
  \institution{The University of Virginia}
  \city{Charlottesville}
  \state{VA}
  \country{USA}}
\email{aawatson@virginia.edu}

\renewcommand{\shortauthors}{Yuxuan Liu and Amanda Watson, et al.}

\begin{abstract}
\vspace{-0.1cm}
Continuous volume of oxygen ($\mathrm{O}_2$) consumed ($\text{VO}_2$) monitoring is important for both medicine and exercise physiology. It reflects both metabolic status in clinical care and aerobic capacity during exercise. However, many studies and consumer-level devices focus on episodic estimates of maximal $\text{VO}_2$, providing limited insight into continuous metabolic dynamics. To enable continuous wearable $\text{VO}_2$ monitoring, we designed \textbf{VO$\mathbf{_2}$ptic}, a miniaturized low-cost system based on multispectral sensing that users can wear on their wrists to capture wavelength-dependent peripheral optical responses. These responses are further transformed into physics-informed multispectral representations. Based on this, we designed a 2-phase $\text{VO}_2$ prediction algorithm. First, an \textit{SVR-based} model performs pointwise nonlinear mapping from the multispectral representations to an initial $\text{VO}_2$ estimate. Then, a custom \textit{Resformer} leverages temporal information to correct the residual of the initial estimate. We implemented the data acquisition stack on our custom wearable hardware and VO$_2$ estimation pipeline on an edge-side computer. For evaluation, we collected data from 11 subjects with 14 visits in an exercise lab. Experiments using leave-one-subject-out cross-validation (LOSOCV) show that VO$_2$ptic achieves an $R^2$ of 0.62 and an MAE of 5.22 mL/kg/min, which outperforms SOTA baselines by 0.45 and 27.0\% on average.
\end{abstract}

\maketitle
\vspace{-0.6cm}

\begin{figure}[h]
    \centering
    \hspace{-0.6cm} %
    \begin{tikzpicture}
    \begin{axis}[
        width=1.1\columnwidth,
        height=0.5\columnwidth,
        axis lines=middle,
        axis line style={-{Stealth[scale=1.0]}, thick},
        xlabel={Mobility},
        xlabel style={at={(ticklabel* cs:1)}, anchor=north, font=\small, xshift=-6pt},
        ylabel={Reliability},
        ylabel style={at={(axis description cs:0,0.5)}, anchor=south, font=\small, rotate=90, yshift=10pt, xshift=-5pt},
        xmin=0, xmax=115, ymin=0, ymax=115,
        xtick={5, 50},
        xticklabels={Static, Mobile},
        xticklabel style={font=\small, yshift=2pt},
        extra x ticks={95},
        extra x tick labels={Wearable},
        extra x tick style={xticklabel style={anchor=north east, xshift=7pt, font=\small}},
        ytick={5, 50, 95},
        yticklabels={Low, Medium, High},
        yticklabel style={font=\small, rotate=90, anchor=base, yshift=4pt},
        grid=both,
        grid style={line width=.1pt, draw=gray!10},
        clip=false %
    ]

    \begin{scope}[on background layer]
        \fill[colorAcademic, opacity=0.1] (axis cs:83, 80) rectangle (axis cs:114, 115);
        \draw[densely dashed, colorAcademic, thick] (axis cs:83, 80) rectangle (axis cs:114, 115);
        \node[colorAcademic, font=\bfseries\tiny, anchor=south] at (axis cs:97.5, 100) {Ideal Zone};
    \end{scope}

    \addplot[scatter ours, color=colorAcademic]
        coordinates {(95.5, 90)}
        node[right=1.5pt, font=\bfseries\small, color=colorAcademic] {$\text{VO}_2$ptic}
        coordinate (oursPoint); %

    \addplot[scatter VO2, color=colorAcademic]
        coordinates {(91, 66)} node[right=1pt, font=\bfseries\small] {Ref~\cite{shandhi2020estimation,hsiao2025machine}};
    \addplot[scatter VO2max, color=colorAcademic]
        coordinates {(91, 51)} node[right=1pt, font=\bfseries\small] {Ref~\cite{leboeuf2014earbud,parak2017estimating,lester2009validated}};
    \addplot[scatter strap-on, color=colorConsumer]
        coordinates {(50, 103)} node[right=1.5pt, font=\bfseries\small] {COSMED~\cite{caldaroni_cosmed_nodate}};
    \addplot[scatter clinical, color=colorClinical]
        coordinates {(7, 105)} node[right=1.5pt, font=\bfseries\small] {Parvo Medics~\cite{noauthor_parvo_2013}};

    \addplot[scatter cots, color=colorConsumer]
        coordinates {(109, 8)} node[left=1.5pt, font=\bfseries\small] {Google Pixel, Samsung~\cite{noauthor_what_nodate,noauthor_work_nodate}};
    \addplot[scatter cots, color=colorConsumer]
        coordinates {(109, 22)} node[left=1.5pt, font=\bfseries\small] {Apple Watch~\cite{noauthor_track_nodate}};
    \addplot[scatter cots, color=colorConsumer]
        coordinates {(109, 36)} node[left=1.5pt, font=\bfseries\small] {Garmin~\cite{noauthor_garmin_nodate}};

    \node[anchor=center, draw=gray!20, line width=0.5pt, inner sep=0pt] (proto) at (axis cs:60, 61.8) {
        \includegraphics[width=2.6cm, height=1.5cm]{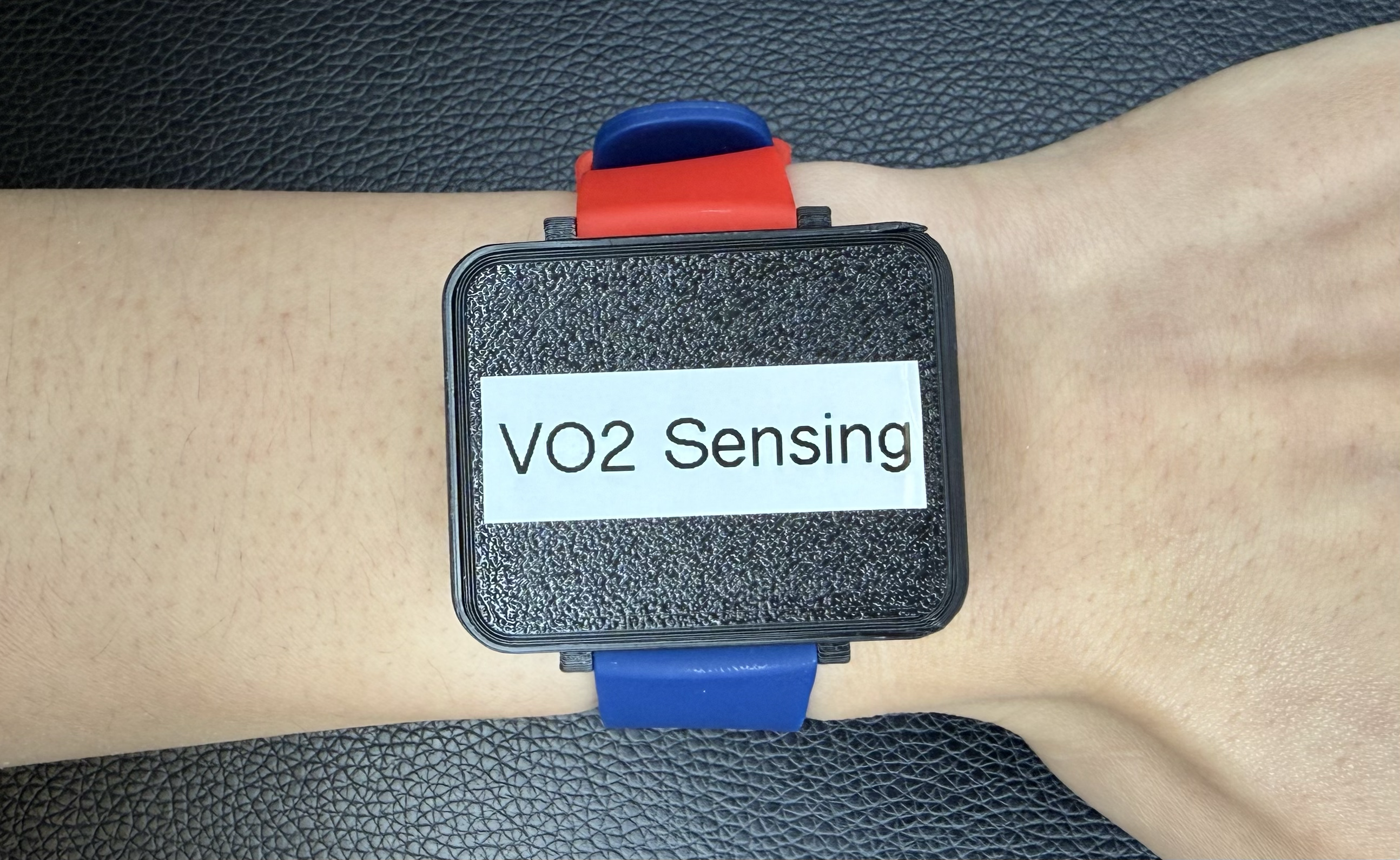}
    };

    \draw[-{Stealth[scale=1.2]}, colorAcademic, thick]
        (oursPoint) -- (proto.east);

    \matrix [
        draw, thick, densely dashed, fill=white, fill opacity=0.9,
        rounded corners=2pt, matrix of nodes, anchor=south west,
        at={(axis cs:2,5)}, font=\small, row sep=2pt, inner sep=2.5pt,
        nodes={anchor=west, inner sep=1pt}, ampersand replacement=\&
    ] {
        \fill[colorClinical] (0,0) circle (2.5pt); \& Clinical-level \\
        \fill[colorConsumer] (0,0) circle (2.5pt); \& Consumer-level \\
        \fill[colorAcademic] (0,0) circle (2.5pt); \& Research-level \\
        \draw[densely dashed, thick] (0,0) circle (2.5pt); \& $\text{VO}_2$max-based \\
    };

    \end{axis}
    \end{tikzpicture}
    \vspace{-0.84cm}
    \caption{\textbf{$\text{VO}\mathbf{_2}$} sensing across mobility and reliability}
    \label{related_work}
    \vspace{-0.76cm}
\end{figure}

\section{Introduction}
    \label{Introduction}
    \begin{figure*}[t]
\centering
    \includegraphics[width=0.83\textwidth]{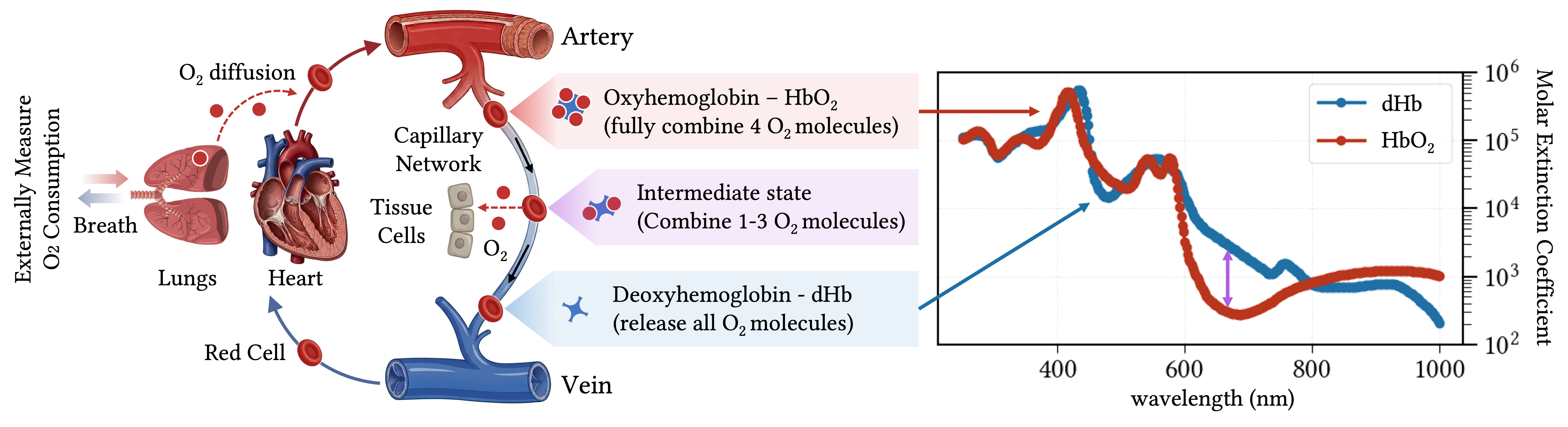}
    \vspace{-0.5cm}
    \caption{O$\mathbf{_2}$ transportation process and transition between $\text{HbO}\mathbf{_2}$ and dHb}
    \label{background}
    \vspace{-0.6cm}
\end{figure*}

Cardiorespiratory fitness (CRF) measures the body's ability to supply $\text{O}_2$ during sustained physical activities. This critical indicator is widely recognized to assess cardiac function, prevent chronic diseases, and predict premature mortality~\cite{perry2024proteomic,kodama2009cardiorespiratory,cheng2025prospective}. According to the American Heart Association, every metabolic equivalent (1-MET) CRF increase is associated with a 10\%-25\% reduction in all-cause mortality risk~\cite{ross2016importance}.
$\text{VO}_2$ is globally accepted as the gold standard to evaluate cardiorespiratory function~\cite{gonzales2021cardiorespiratory}. It not only reflects the efficiency of respiratory gas exchange but also reveals the circulatory capacity for cardiac output and $\mathrm{O}_2$ utilization~\cite{patel2024cardiopulmonary,christie1987determination,swank_modest_2012}, making it a pivotal metric to support proactive chronic disease prevention and define safety boundaries against fatigue during intense exertion.

Despite its paramount importance, continuous $\text{VO}_2$ tracking in daily life and high-intensity training remains challenging. The clinical gold standard relies on expensive and bulky gas analyzers ~\cite{noauthor_parvo_2013, caldaroni_cosmed_nodate_cart}. Although some portable clinical metabolimeters improve device mobility,
their heavy face masks limit usability and reduce user comfort~\cite{caldaroni_cosmed_nodate}. Commercial wearables~\cite{noauthor_garmin_nodate,noauthor_track_nodate,noauthor_what_nodate,noauthor_work_nodate} and academic studies
~\cite{hsiao2025machine,parak2017estimating,leboeuf2014earbud} have attempted to estimate $\text{VO}_2$ using modalities indirectly related to $\mathrm{O}_2$ consumption.
However, these approaches remain limited. Some methods focus solely on maximal VO$_2$ level~\cite{parak2017estimating}. Photoplethysmography (PPG)-based methods often operate on a temporal and spectral scale that is decoupled from the underlying physiological kinetics of O$_2$ transport~\cite{ray2021review, li2024understanding}. ECG and SCG-based estimation may suffer from frequency overlap between respiratory harmonics and systolic cardiac features during high-intensity exercise~\cite{shandhi2020estimation}.
Consequently, the research question this paper aims to solve is how to enable continuous and low-cost wearable $\text{VO}_2$ monitoring with low-frequency sampling by leveraging signals physiologically coupled with $\mathrm{O}_2$ consumption.

VO$_2$ reflects whole-body O$_2$ consumption and serves as a systemic measure of metabolic demand~\cite{guyton2006text}. As metabolic activity changes, coordinated variations occur in peripheral blood flow and tissue oxygenation, producing wavelength-dependent optical responses in peripheral tissue~\cite{joyner2015regulation}. These responses can be measured spectroscopically because the optical fingerprints of hemoglobin (Hb) vary with oxygenation across the visible and infrared spectra~\cite{prahl1999optical}.
Inspired by this, we aim to track $\text{VO}_2$ dynamics continuously via multispectral sensing of wrist tissue. However, translating this insight into a wearable system faces two major challenges:

\noindent\textbf{(C1) Physiological Spectral Confounding.} Subtle $\mathrm{O}_2$-related physiological spectral signatures can be masked by individual anatomical variations and common-mode interference, such as the motion-induced non-specific variations across all channels. When photons propagate through biological tissue, wavelength-dependent absorption and scattering modulate the measured optical responses~\cite{lai_investigating_2021,matthews_deep_2014}. It is challenging to preserve the physiologically relevant spectral information while reducing these dominant optical confounders.

\noindent\textbf{(C2) Temporal Misalignment \& Dynamic Hysteresis.} Peripheral optical responses can be temporally misaligned with systemic VO$_2$ during metabolic transitions due to circulatory transit and metabolic response dynamics~\cite{mcardle2010exercise}. For instance, when exercise abruptly stops, peripheral optical signals may change rapidly with altered blood flow, while $\text{VO}_2$ can remain elevated during excess post-exercise $\mathrm{O}_2$ consumption~\cite{gaesser1984metabolic}. Thus, instantaneous peripheral optical measurements may not correspond to the concurrent systemic $\text{VO}_2$, making dynamic transitions difficult to track accurately.

To address these challenges, we propose \textbf{VO$\mathbf{_2}$ptic}, the first wearable system for continuous $\text{VO}_2$ monitoring based on low-frequency multispectral optical sensing, with 2 specific solutions.

\noindent\textbf{(S1)} To tackle (C1), we construct a \textbf{physics-informed} multispectral representation framework based on the Modified Beer-Lambert Law~\cite{wang2007biomedical}. By combining raw PD responses, DC components, and cross-wavelength ratio-based features, we preserve physiologically relevant spectral information while reducing optical confounding.
This not only mitigates feature noise at its source but also regularizes the dynamic ranges of features to constrain the optimization landscape within a physically robust and physiologically interpretable subspace.

\noindent\textbf{(S2)} To tackle (C2), we design a two-phase \textbf{data-driven} $\text{VO}_2$ prediction framework. In phase 1, an SVR-based model performs an instantaneous pointwise nonlinear mapping from the multispectral representations to an initial $\text{VO}_2$ estimate. In phase 2, a Resformer- based model performs temporal residual correction leveraging the temporal information that pointwise estimation cannot capture.

To validate VO$_2$ptic, we develop a highly integrated wearable system covering 17 optical bands ranging from 415nm to 1650nm with a sampling frequency of 0.2Hz. VO$_2$ptic is evaluated via an IRB-approved incremental cycling $\text{VO}_2$ max protocol.
The experimental dataset includes 14 visits from 11 subjects. Following a strict LOSOCV framework, VO$_2$ptic achieves an MAE of 5.22 mL/kg/min and an $R^2$ of 0.62,
which outperforms SOTA baselines~\cite{hsiao2025machine,spathis_longitudinal_2022,amelard_temporal_2021} by an average of 27.0\% on MAE and 0.45 on $R^2$.

In summary, the main contributions are as follows:

\noindent\textbf{(1)} We propose VO$_2$ptic, the first low-cost and wearable system specialized for continuous $\text{VO}_2$ monitoring that integrates multispectral optical sensing with low-frequency sampling.

\noindent\textbf{(2)} We establish a physics-informed feature extraction framework combining raw PD responses, DC components, and cross-wavelength ratio-based features to preserve physiologically relevant spectral information while reducing optical confounding.

\noindent\textbf{(3)} We design a two-phase $\text{VO}_2$ prediction framework combining instantaneous pointwise SVR-based estimation with Resformer-based temporal residual correction to address the temporal misalignment between peripheral optical responses and systemic $\text{VO}_2$.

\noindent\textbf{(4)} We develop a 17-LED multispectral wearable device and evaluate the system performance through an incremental cycling protocol under the LOSOCV framework.

The remainder of the paper is organized as follows. Section \ref{Background} details background and related work. Section \ref{SystemArchitecture} presents the system architecture of VO$_2$ptic, followed by novel designs in Sections \ref{Hardware} and \ref{Software}. Sections \ref{Evaluation} and \ref{Discussion} evaluate and discuss our system. Section \ref{Conclusion} concludes the paper.

\begin{figure*}[t]
\centering
    \includegraphics[width=0.98\textwidth]{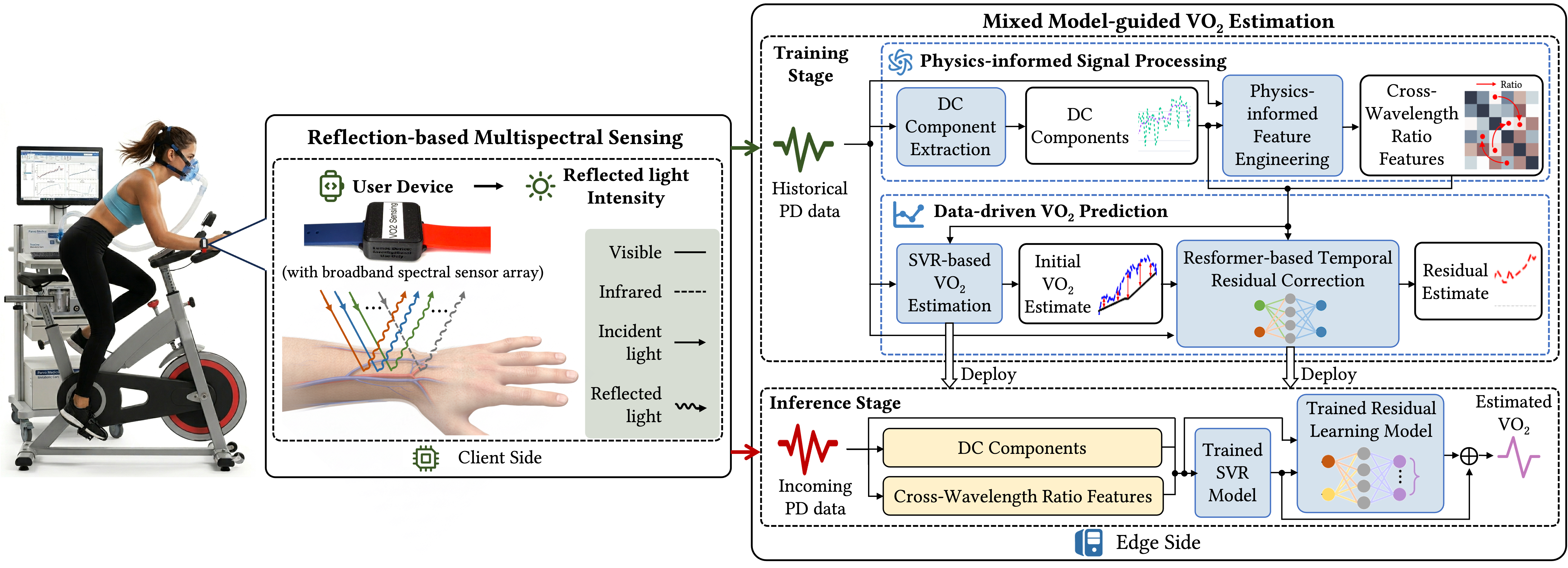}
    \vspace{-0.4cm}
    \caption{VO$\mathbf{_2}$ptic system architecture.}
    \label{system overview}
    \vspace{-0.55cm}
\end{figure*}

\vspace{-0.4cm}

\section{Background and Related Work}
    \label{Background}
    $\mathrm{O}_2$ transport is mediated by the circulatory system, where inhaled $\mathrm{O}_2$ diffuses from the alveoli into the bloodstream and is delivered to tissues through arterial circulation (Fig.\ref{background}\footnote{The artery, vein, and heart illustrations in Fig.\ref{background} and the hand illustration in Fig.\ref{system overview} and Fig.\ref{motion_wrist_displacement}-\ref{motion_device_displacement} are generated by Nano Banana 2 in Google Gemini and edited by the authors.})~\cite{mcardle2010exercise}. As blood flows through capillary networks, $\mathrm{O}_2$ diffuses into cells for metabolic utilization, while waste gases return via venous blood for exhalation. Hb in red blood cells serves as the primary $\mathrm{O}_2$ carrier~\cite{guyton2006text}. Each Hb molecule contains four binding sites that bind $\mathrm{O}_2$, forming oxyhemoglobin ($\text{HbO}_2$) in $\mathrm{O}_2$-rich environments and releasing $\mathrm{O}_2$ in tissues where demand is higher. This transition between $\text{HbO}_2$ and deoxyhemoglobin (dHb) reflects the tissue $\mathrm{O}_2$ consumption.

The Fick equation, $V\mathrm{O}_2 = Q \times (C_a\text{O}_2 - C_v\text{O}_2)$, describes the systemic physiological determinants of $\mathrm{O}_2$ consumption~\cite{guyton2006text}. $Q$ is cardiac output, while $C_a\text{O}_2$ and $C_v\text{O}_2$ are the $\mathrm{O}_2$ content of arterial and venous blood, respectively. Thus, systemic $\text{VO}_2$ is jointly determined by circulatory blood flow
and net $\mathrm{O}_2$ extraction from arterial blood by the tissues. Changes in systemic metabolic demand therefore involve coordinated circulatory and peripheral hemodynamic responses, which alter blood flow and oxygenation in peripheral tissues~\cite{joyner2015regulation}. Prior studies have shown that peripheral muscle oxygenation varies systematically with systemic $\text{VO}_2$ and that local muscle oxygenation and pulmonary $\text{VO}_2$ exhibit coupled kinetics during exercise transitions~\cite{kawaguchi2001kinetics,grassi2003muscle}.

Importantly, exercise-induced hemodynamic and oxygenation responses are not confined to the actively recruited muscles. For example, during leg exercise, inactive peripheral tissues, including the forearm and other non-exercising or non-locomotor muscles, have shown blood flow and oxygenation changes~\cite{ogata2004kinetics,yogev2022comparing,shiroishi2009decreased}.
Moreover, muscle oxygenation-related transitions have been associated with systemic exercise thresholds during both cycling and running~\cite{feldmann2022muscle}. A recent systematic review further summarizes muscle oxygenation responses across diverse exercise and sports settings~\cite{perrey2024muscle}. Together, these findings suggest that accessible peripheral sites, such as the wrist, may provide informative observations of systemic physiological responses across different exercise conditions. However, local wrist hemodynamic and oxygenation changes are not assumed to be identical to the systemic arterial-venous $\mathrm{O}_2$ content difference. Instead, they are treated as peripheral responses physiologically coupled with systemic metabolic demand.

Compared to clinical devices measuring the difference in $\mathrm{O}_2$ content between inhaled and exhaled air~\cite{writing2012clinical}, changes in Hb oxygenation provide a complementary view of $\mathrm{O}_2$ delivery and utilization in peripheral tissues~\cite{guyton2006text}.
Studies show dHb and $\text{HbO}_2$ exhibit distinct absorption patterns across visible and infrared wavelengths (Fig.\ref{background})~\cite{nitzan2014pulse}, with intermediate states forming weighted mixtures of the two spectra~\cite{wang2007biomedical,webster1997design}. These wavelength-dependent absorption characteristics provide the physical basis for noninvasive observation of peripheral oxygenation dynamics.

\vspace{-0.4cm}

\subsection{Related Work \& Motivation}
Fig.\ref{related_work} compares three levels of $\text{VO}_2$ tracking systems.
Clinical gold-standard systems rely on bulky metabolic gas analyzers~\cite{noauthor_parvo_2013}, costing over \$30k and requiring supervised graded exercise protocols ex- ceeding \$2k per test.
For consumer-level systems, although some portable devices, such as COSMED K5~\cite{caldaroni_cosmed_nodate}, adopt a strap-on design to improve mobility, the required face mask remains bulky and impractical for daily activities or long-term monitoring.

Existing consumer wearables (e.g., Garmin, Apple Watch, Pixel Watch, Samsung Galaxy Watch) primarily rely on heart rate and motion-derived features that are correlated with metabolic demand but do not directly measure the $\mathrm{O_2}$ transport process itself.
Consequently, these systems are generally designed to provide episodic estimates of VO$_2$ max or related fitness metrics. While valuable for assessing overall cardiorespiratory fitness, these summary metrics provide limited visibility into continuous metabolic dynamics, physiological recovery, and transient changes in $\mathrm{O_2}$ utilization.

Prior research system ~\cite{shandhi2020estimation} fuses multi-modal ECG and SCG signals for $\text{VO}_2$ estimation, but this can be sensitive to the frequency blending between respiration
artifacts and systolic cardiac features during high-intensity exercise.
With advances in optical spectral sensing~\cite{10.1145/3666025.3699375,10.1145/3570361.3613296,li2025mobichem}, biomarker monitoring has emerged as an application~\cite{10.1145/3384419.3430720,sharma2025glucosense,10.1145/3714394.3754412,10.1145/3596599,10.1145/3447993.3483241,10.1145/3666025.3699365,10.1145/3569502}.
Most $\text{VO}_2$ tracking systems rely on PPG signals~\cite{hsiao2025machine,parak2017estimating,leboeuf2014earbud}, but three limitations remain.
First, they typically use only red and infrared wavelengths, lacking isosbestic references and deeper spectral coverage to separate oxygenation-related variations from motion artifacts.
Second, their high sampling rates (100-265Hz) substantially exceed the dominant 0–0.05Hz range of $\text{VO}_2$ dynamics~\cite{hoffman2014physiological,edwards1999vo2}, increasing data volume and sensing overhead.
Third, many methods ignore $\mathrm{O}_2$ transport physiology or spectral absorption models, leading to limited interpretability. %
Based on this, this paper aims to enable continuous and low-cost wearable $\text{VO}_2$ moni- toring through low-frequency multispectral sensing of peripheral optical responses physiologically coupled with $\mathrm{O}_2$ consumption.

\vspace{-0.3cm}

\section{System Architecture}
    \label{SystemArchitecture}
    To monitor the $\text{VO}_2$ level continuously, we develop VO$_2$ptic. The system architecture is shown in Fig.\ref{system overview}.
VO$_2$ptic comprises a reflection-based multispectral sensing module and a mixed model-guided $\text{VO}_2$ estimation module.
VO$_2$ptic first uses customized hardware to sequentially emit light at multiple wavelengths and collect the reflected optical responses from wrist tissue.
These measurements are transformed into physics-informed multispectral representations combining raw PD responses, DC components, and ratio-based fea- tures. An SVR-based model provides an instantaneous pointwise $\text{VO}_2$ estimate, followed by a Resformer-based model that captures temporal dependencies to correct systematic residual errors.

\noindent To achieve these goals, VO$_2$ptic integrates three components:

\noindent$\bullet$ \textit{VO$_2$ptic Hardware} (Sec. \ref{Hardware}): We design a miniaturized wearable device with broadband LED and PD arrays spanning visible and infrared bands to capture wavelength-dependent optical responses associated with peripheral hemodynamics and tissue oxygenation across different tissue sampling depths.

\noindent$\bullet$ \textit{Physics-informed Signal Processing} (Sec. \ref{physics_informed}): We combine raw PD responses, DC components, and ratio-based features to construct physics-informed representations preserving physiologically relevant spectral information and reducing optical confounding.

\noindent$\bullet$ \textit{Data-driven $\text{VO}_2$ Prediction} (Sec. \ref{data_driven}): We design a 2-phase framework with an SVR-based model for initial pointwise $\text{VO}_2$ estimation and a Resformer-based model for temporal residual correction.

\vspace{-0.2cm}

\section{Wearable Multispectral Device}
    \label{Hardware}
    \vspace{-0.1cm}
To collect optical measurements across a broad spectral range from the human body, we design the VO$_2$ptic hardware as a compact wearable multispectral sensing device.
Existing wearable devices are limited to a few spectral bands and high-frequency PPG sampling~\cite{hsiao2025machine,alharbi2018applicable}.
The optical signatures associated with hemodynamics and oxygenation states, as well as tissue- and background-dependent properties, vary across spectral regions, such that relying on measurements from only a few spectral bands may omit some complementary optical information.
Meanwhile, $\mathrm{O}_2$ consumption dynamics evolve on a much slower physiological timescale, making high sampling rates highly redundant for tracking the transitions in systemic $\mathrm{O}_2$ transport and metabolic rate.
Under this task-specific setting, a substantially lower sampling rate is sufficient to preserve VO$_2$ signal fidelity while significantly reducing sensing, storage, computation, and energy overhead.
Consequently, VO$_2$ptic hardware explores broadband multispectral sensing with a low sampling rate of 0.2Hz, sufficient to capture complementary optical contrasts across spectral regions and track slow-varying $\text{VO}_2$ dynamics while reducing the cost of goods to about \$230 (Fig.\ref{hardware}).

\vspace{-0.2cm}

\subsection{Hybrid Multiplexing Sensing Architecture}

\begin{figure*}[t]
\centering
    \includegraphics[width=0.94\textwidth]{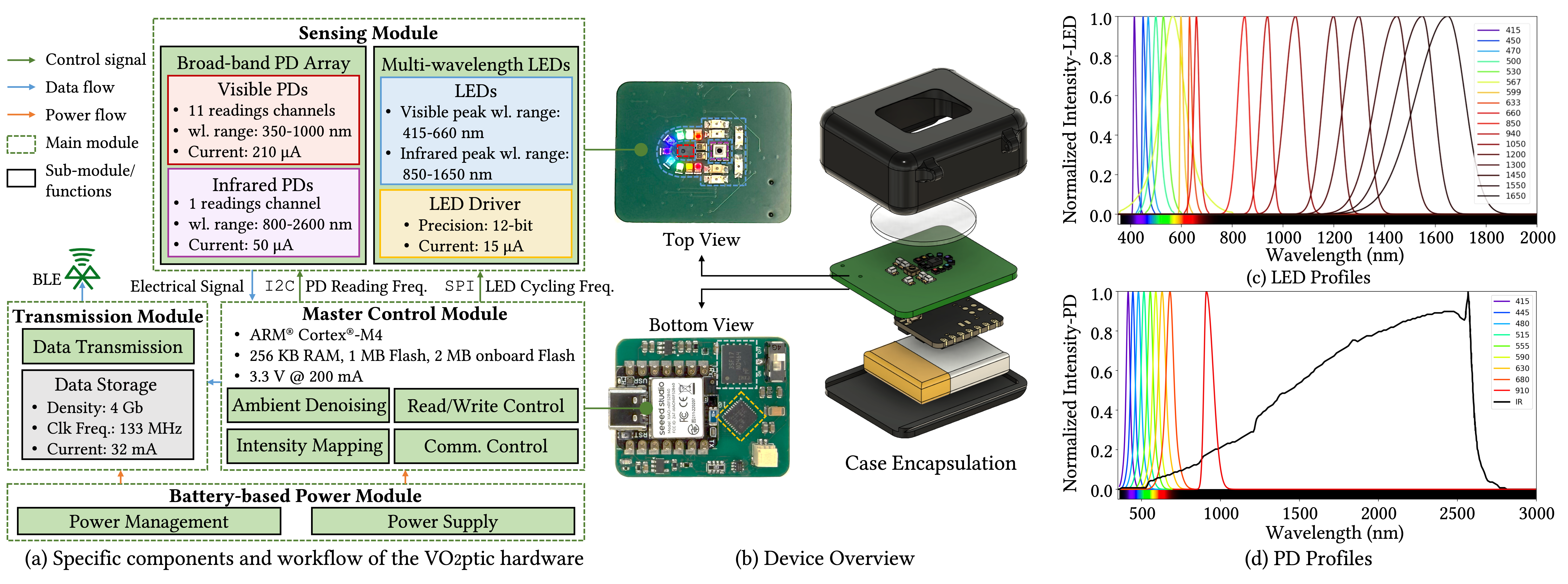}
    \vspace{-0.5cm}
    \caption{VO$\mathbf{_2}$ptic hardware design overview.}
    \label{hardware}
    \vspace{-0.55cm}
\end{figure*}

VO$_2$ptic hardware achieves multispectral optical sensing via the combination of sequential multi-wavelength illumination and filter-based multi-channel photodetection. The optical measurements are generated through a three-stage pipeline:
coordinated light emission, multi-spectral acquisition, and on-device signal processing.

In the emission stage, the master controller synchronizes a temporal multiplexing scanning cycle, sequentially driving the LED array from 415nm to 1650nm. At each time slot, only one LED channel is activated, ensuring the measured reflected optical response can be uniquely attributed to the corresponding illumination wavelength range. This sequential excitation enables wavelength-dependent optical measurements while avoiding spectral ambiguity between simultaneously emitted channels. The reported 0.2-Hz sampling rate refers to the repetition rate of one complete temporal-multiplexing cycle covering all LED channels, while per-LED optical acquisitions occur sequentially at a much faster rate in each cycle.

Concurrently, the PD array captures reflected optical signals through a spatial multiplexing filter array spanning the visible and infrared spectrum. For a specific illumination band, each filter shows a distinct response magnitude depending on the spectral overlap between the LED emission profile and the PD filter band. This filter-based multi-channel acquisition enables spectrally differentiated measurements from a single illumination event. As illustrated in Fig.\ref{hardware}(c) and (d), the LEDs are not strictly monochromatic, thus producing responses across multiple PD channels. These cross-channel responses form a richer response matrix than a conventional single-channel measurement and provide complementary optical contrasts across the sensing range. Moreover, LED emission levels are normalized to prevent PD channel saturation and maintain balanced SNR across the sensing range.

In the signal processing stage, the MCU aggregates the electrical outputs from the PD channels and converts them into digital optical intensity readings. Periodic LED-off measurements are further used for channel-wise ambient-light subtraction to reduce background interference. By providing multi-channel spectral separability across visible and infrared wavelengths, this hybrid multiplexing sensing architecture enables VO$_2$ptic to capture a wavelength-dependent optical response matrix rather than a single intensity measurement, forming the foundation for multispectral physiological analysis.

\subsection{Hardware Implementation}
\noindent$\bullet$ \textit{Broadband Sensing Matrix}:
To establish a physiologically grounded feature space, our spectral selection strategy spans three distinct bio-optical bands, each targeting specific light-tissue interaction mechanisms:
(1) The visible band covers major Hb absorption features and isosbestic points, providing sensitivity to superficial microvascular hemodynamics.
(2) The near-infrared band leverages the tissue optical window with reduced melanin absorption and deeper photon penetration, providing sensitivity to deeper oxygenation-related responses.
(3) The short-wave infrared band covers characteristic absorption features of water and structural tissue constituents, providing complementary sensitivity to background variations.

However, broader spectral coverage also increases implementation overhead, motivating a practical trade-off among sensing capability, system complexity, and power consumption.
In the current implementation, the sensing array combines 17 discrete LEDs (415nm, 450nm, 470nm, 500nm, 530nm, 567nm, 599nm, 633nm, 660nm, 850nm, 940nm, 1050nm, 1250nm, 1300nm, 1450nm, 1550nm, and 1650nm) driven by a TLC5947 LED driver with 12-bit precision
and 2 specialized PDs, namely an 11-channel AS7341 (350-1000nm) and an MTSM2601SMF1-030 InGaAs PD (800-2600nm) covering the visible and infrared range of our LEDs. Compared to the commercial chip, such as AS7265X (410-940nm), VO$_2$ptic provides broader spectral coverage extending into the short-wave infrared range, serving as a task-specific component for VO$_2$ sensing.

\noindent$\bullet$ \textit{Physical \& Operational Characteristics}: The finalized VO$_2$ptic hardware prototype is enclosed in a $34.5\times40.5\times18.11$mm wrist-worn package with a total weight of 72g. The device is powered by a 500-mAh LiPo battery and provides approximately 13h of continuous operation per charge under the nRF52840 Bluetooth configuration. The battery requires approximately 6h for a full charge, and the measured average sensing power consumption is 29mW. Across the evaluated temperatures, the readings across all channels change by an average of only 1.3\% at $1^\circ$C and 1.9\% at $46.5^\circ$C relative to $25^\circ$C. Across the tested surface fluid volumes, the readings across all channels change by an average of only 4.8\% at 0.05mL and 8.9\% at 0.15mL relative to dry conditions.

\vspace{-0.25cm}

\section{Mixed Model-guided V$\mathbf{O_2}$ Estimation}
    \label{Software}
    \vspace{-0.05cm}

\subsection{Physics-informed Signal Processing}
\label{physics_informed}

\subsubsection{Physical Process Modeling}
To establish a formal relationship between the PD responses and $\text{VO}_2$, we perform physical modeling of the VO$_2$ptic hardware sensing process. As supported by prior studies summarized in Sec.\ref{Background}, the systemic-level Fick principle re- lates $\text{VO}_2$ to cardiac output and the arterial-venous O$_2$ content difference. The systemic O$_2$ consumption changes are associated with peripheral hemodynamic and oxygenation responses. Accordingly, this model focuses on how these peripheral physiological responses are reflected in the wrist multispectral optical measurements, providing the physical basis for subsequent feature engineering and model architecture design.
To facilitate the derivation, we first define 3 fundamental physical quantities at a specific wavelength. To describe light transport within highly scattering tissue, we introduce the Modified Beer-Lambert Law~\cite{wang2007biomedical},
\begin{equation}
I(\lambda, t) = I_0(\lambda) \cdot e^{-(\mu_a(\lambda, t) \cdot d(\lambda) \cdot DPF(\lambda) + G)}
\label{law}
\vspace{-0.1cm}
\end{equation}
where $I(\lambda, t)$ represents the raw PD response on wavelength $\lambda$ at time $t$. $I_0$ is the incident light intensity. $d$ is the geometric distance between the LED and the PD; $DPF$ is the differential pathlength factor that compensates for the increased optical path length caused by intense scattering, with values varying across visible and infrared bands. $G$ is the geometry-dependent constant representing the intrinsic power loss due to skin surface reflection and photon escape, which remains stationary for a fixed sensor-tissue interface. $\mu_a$ is the total absorption coefficient of the tissue,
expressed as,
\vspace{-0.1cm}
\begin{equation}
\mu_a(\lambda, t) = {\textstyle \sum}_i \epsilon_i(\lambda) C_i(t) + \mu_{base}(\lambda)
\label{mu_a}
\vspace{-0.1cm}
\end{equation}
where $\epsilon$ is the molar extinction coefficient, $i$ is the index of possible chromophores, such as $\text{HbO}_2$, and $C(t)$ is corresponding time-variant concentration. $\mu_{base}$ is the absorption coefficient of invariants such as skin and other static anatomical structures.

Secondly, to decouple the anatomical background from complex dynamic signals, we introduce the DC component~\cite{allen2007photoplethysmography}. It reflects the subject's less static and more slowly changing tissue characteristics, such as skin melanin, baseline blood volume, and vascular distribution. In practical implementation, it is defined as the moving average of the raw signal within a temporal window,
\vspace{-0.1cm}
\begin{equation}
\begin{split}
&DC(\lambda) = \frac{1}{T} \int_{t-T}^{t} I(\lambda, \tau) d\tau \\
&\approx I_0(\lambda) \cdot e^{-\{[\sum_i \epsilon_i(\lambda)\bar{C}_i(T)+\mu_{base}(\lambda)] \cdot d(\lambda) \cdot DPF(\lambda) + G\}}
\label{dc}
\end{split}
\vspace{-0.3cm}
\end{equation}
where $\bar{C}_i(T)$ is the mean concentration of chromophore $i$ over the window length $T$. The DC component establishes a personalized optical baseline by capturing the quasi-static properties. Specifically, it effectively isolates the stationary anatomical background, $\mu_{base}$, alongside the local mean metabolic state, $\sum_i \epsilon_i(\lambda)\bar{C}_i(T)$, by filtering out high-frequency physiological oscillations.
This provides a slowly varying optical baseline relative to transient metabolic perturbations.

Finally, to simplify the derivation and eliminate the hardware constants $I_0$ and $G$, we define the first-order ratio $R_{\lambda}$, representing the normalized intensity of raw signal relative to static background,
\vspace{-0.2cm}
\begin{equation}
R_{\lambda} = \frac{I(\lambda, t)}{DC(\lambda)} = e^{- d(\lambda) \cdot DPF(\lambda) \cdot \sum_i \epsilon_i(\lambda)\Delta{C}_i(t)}
\label{r_lamda}
\end{equation}
where $\Delta{C}_i(t)$ is the concentration change of chromophore $i$ at time $t$. The total concentration changes are primarily attributed to Hb changes under the assumption that non-Hb chromophores remain approximately constant between adjacent time points, which is
\begin{equation}
{\textstyle \sum_i} \epsilon_i(\lambda)\Delta{C}_i(t) = \epsilon_{HbO_2}(\lambda) \Delta[HbO_2] + \epsilon_{dHb}(\lambda) \Delta[dHb]
\label{delta_mu}
\end{equation}
$\Delta[HbO_2]$ and $\Delta[dHb]$ are the concentration changes of $\text{HbO}_2$ and dHb. The $R_{\lambda}$ fluctuations directly reflect $\mathrm{O_2}$ exchange activity within the tissue. More importantly, the ratio-based $R_{\lambda}$ also maps raw optical signals from diverse channels onto a consistent relative scale, which eliminates cross-channel scaling disparities through normalization and forms a robust physiological feature space resilient to common-mode interference.
Following the definitions, the Fick Equation can be reformulated as,
\vspace{-0.1cm}
\begin{equation}
V\mathrm{O}_2 = Q \cdot \sigma \cdot [Hb]_{total} \times (Sa\text{O}_2 - Sv\text{O}_2)
\label{fick_change}
\vspace{-0.1cm}
\end{equation}
where $\sigma$ is $\text{O}_2$ binding capacity of Hb, also known as Hüfner's Constant~\cite{pittman2016regulation}. $[Hb]_{total}$ is total Hb concentration. $Sa\text{O}_2$ and $Sv\text{O}_2$ are arterial and venous $\text{O}_2$ saturation, representing $\text{O}_2$ levels before and after tissue perfusion.
Their difference reflects tissue O$_2$ extraction and is mathematically expressed as,

\vspace{-0.1cm}
\begin{equation}
    Sa\text{O}_2 - Sv\text{O}_2 = \frac{\Delta [HbO_2]}{[Hb]_{total}} = \mathcal{F}\left[\frac{\Delta [HbO_2]_w}{[Hb]_{total,w}}\right]
\end{equation}
where \(\Delta[HbO_2]_w\) is the change in local HbO$_2$ concentration within the sampled wrist tissue, \([Hb]_{total,w}\) is the corresponding local total Hb concentration, and \(\mathcal{F}(\cdot)\) represents the implicit physiological mapping relating the local oxygenation change at the wrist to the systemic arterial-venous O$_2$ saturation difference.

To obtain the above difference with collected data, for any selected wavelength pair, \(\lambda_m\) and \(\lambda_n\), we obtain the following relationship related to \(R_\lambda\),
\begin{equation}
\frac{\ln R_{\lambda_m}}{\ln R_{\lambda_n}} = k_{mn} \cdot \frac{\epsilon_{HbO_2}(\lambda_m)\Delta [HbO_2]_w + \epsilon_{dHb}(\lambda_m)\Delta [dHb]_w}{\epsilon_{HbO_2}(\lambda_n)\Delta [HbO_2]_w + \epsilon_{dHb}(\lambda_n)\Delta [dHb]_w}
\label{r_equation}
\end{equation}
where $k_{mn}=[d(\lambda_m)DPF(\lambda_m)]/[d(\lambda_n)DPF(\lambda_n)]$. Thus, the $\mathrm{O_2}$ saturation change can be derived as
\begin{equation}
Sa\text{O}_2 - Sv\text{O}_2 = \mathcal{F}\left[\frac{K_1 \cdot \ln R_{\lambda_m} + K_2 \cdot \ln R_{\lambda_n}}{K_3 \cdot \ln R_{\lambda_m} + K_4 \cdot \ln R_{\lambda_n}}\right]
\label{o2_saturation}
\end{equation}
The coefficient array $K$ is determined by the Hb molar extinction coefficients and the wavelength-dependent optical terms associated with the selected wavelength pair,
showing that this difference can be related to a nonlinear combination of $R_{\lambda}$. Eq.(\ref{o2_saturation}) establishes a composite relationship between the systemic arterial-venous O$_2$ saturation difference and the pairwise wrist optical responses, but it does not imply direct analytical recovery of the systemic quantity from the optical measurements. The pairwise formulation can be applied to different wavelength combinations, which motivates the use of multiple cross-wavelength representations in the subsequent feature design as well.
Based on this, the physical model for $\text{VO}_2$ measurement can be expressed as,
\vspace{-0.05cm}
\begin{equation}
VO_2 = Q \cdot \sigma \cdot [Hb]_{total} \cdot \mathcal{F}\left[\frac{K_1 \cdot \ln R_{\lambda_m} + K_2 \cdot \ln R_{\lambda_n}}{K_3 \cdot \ln R_{\lambda_m} + K_4 \cdot \ln R_{\lambda_n}}\right]
\label{final}
\end{equation}

The quantities described in the analytical model play different roles in VO$_2$ptic. The wavelength-dependent optical responses are directly measured by the sensing hardware, while the DC component and first-order ratio are derived from these measurements. The local HbO$_2$ and dHb changes are introduced through the optical model to describe the peripheral oxygenation-related variations underlying the measured responses.
Cardiac output and the systemic arterial-venous O$_2$ content difference are introduced through the Fick principle to relate systemic VO$_2$ to peripheral responses.
VO$_2$ptic does not directly measure or separately recover these physiological quantities. In summary, VO$_2$ estimation is not a simple linear fitting task, but involves complex coupling among multiple physiological and optical factors. Accordingly, Eq.(\ref{final}) is interpreted as a physical relationship motivating the sensing representation rather than as a closed-form procedure to recover systemic VO$_2$ from wrist measurements. Instead, the analytical model provides the physical rationale for exploiting wavelength-dependent optical contrasts associated with oxygenation-, perfusion-, and tissue-dependent variations relevant to VO$_2$.

To connect the above wavelength-specific analytical formulation with the practical sensing architecture, we further consider the finite emission bandwidth of each LED and the wavelength-dependent sensitivity of each PD. Specifically, the actual LED-PD response is a spectrally integrated measurement rather than the response at a single wavelength.
For the $p$-th LED channel and the $j$-th PD channel, the integrated response can be mathematically formulated as,
\vspace{-0.2cm}
\begin{equation}
    I_j(\lambda_p, t) = \int_{\lambda_l}^{\lambda_u} I_0(\lambda) \cdot e^{-(\mu_a(\lambda, t) \cdot d(\lambda) \cdot \text{DPF}(\lambda) + G)} \cdot S_j(\lambda) \, d\lambda
\label{measurement_model}
\vspace{-0.2cm}
\end{equation}
where $\lambda_p$ denotes the nominal peak of the $p$-th LED channel. $S_j(\lambda)$ is the wavelength-dependent relative spectral sensitivity profile of the $j$-th PD channel. $\lambda_u$ and $\lambda_l$ define the upper and lower integration limits, which represent the boundaries of the spectral intersection between the LED emission spectrum and the PD sensitivity profile.
Accordingly, the DC component is obtained by applying a moving average to the spectrally integrated LED-PD response, while the first-order ratio is derived from the measured response and its corresponding DC component. These measured and derived quantities constitute the practical optical representations used in the subsequent feature design.

\vspace{-0.1cm}
\subsubsection{Feature Design \& Engineering}
Feature engineering aims to decouple the physiological variables relevant for $\text{VO}_2$ estimation while suppressing environmental interference. Based on the physical model, we design 3 feature matrices to serve as the input for the subsequent estimation models:

\noindent$\bullet$ \textit{Ratio-based Features}:
Guided by the Modified Beer-Lambert Law, we construct intra-band and cross-band ratio-based features, $R_{ij}$, where $i$ and $j$ denote selected spectral channels used as the numerator and denominator. These ratios emphasize relative spectral contrasts and help suppress common-mode optical variations during physical activity while preserving wavelength-dependent information associated with hemodynamic and oxygenation changes.

Rather than constructing exhaustive all-pair ratios across all channels, we select physiologically motivated LED-PD pairs span- ning the blue-green (e.g., 445-480 nm) and orange-red (e.g., 590-680 nm) regions. This selective pairing strategy mitigates feature dimensionality explosion, thereby reducing the risk of overfitting. It also limits significant spectral collinearity among derived features and avoids unnecessary propagation of measurement noise.
The selected spectral regions also provide complementary physiological sensitivity. Shorter wavelengths are more affected by tissue scattering and superficial microvascular dynamics, whereas longer wavelengths probe deeper tissue and exhibit distinct Hb absorption characteristics. For each selected pair, we further construct ratio variants using different combinations of raw PD responses and DC components.
Additionally, since VO$_2$ptic measures spectrally integrated LED-PD responses, conventional wavelength-specific logarithmic linearization cannot be directly applied to recover physiological quantities.
Thus, we retain nonlinear ratio representations as input features for downstream data-driven VO$_2$ estimation.

\noindent$\bullet$ \textit{Raw PD Responses \& DC Components}: Although ratio-based features emphasize relative spectral contrasts, they inherently suppress absolute intensity information. Thus, we also incorporate raw PD responses and DC components into multispectral feature matrices.
Raw PD responses capture a comprehensive spectral fingerprint and subtle temporal hemodynamic fluctuations. DC components represent slowly varying baseline optical characteristics, which are obtained via ultra-low-pass filtering.
These baseline responses are influenced by individual anatomical factors, such as melanin content and adipose thickness, and thus provide complementary baseline information for $\text{VO}_2$ estimation.
By retaining global attenuation characteristics and baseline optical states, they reduce the information loss associated with ratio-only normalization.

\vspace{-0.3cm}

\subsection{2-Phase Data-driven V$\mathbf{O_2}$ Prediction}
\label{data_driven}

\begin{figure}[t]
\centering
    \includegraphics[width=0.48\textwidth]{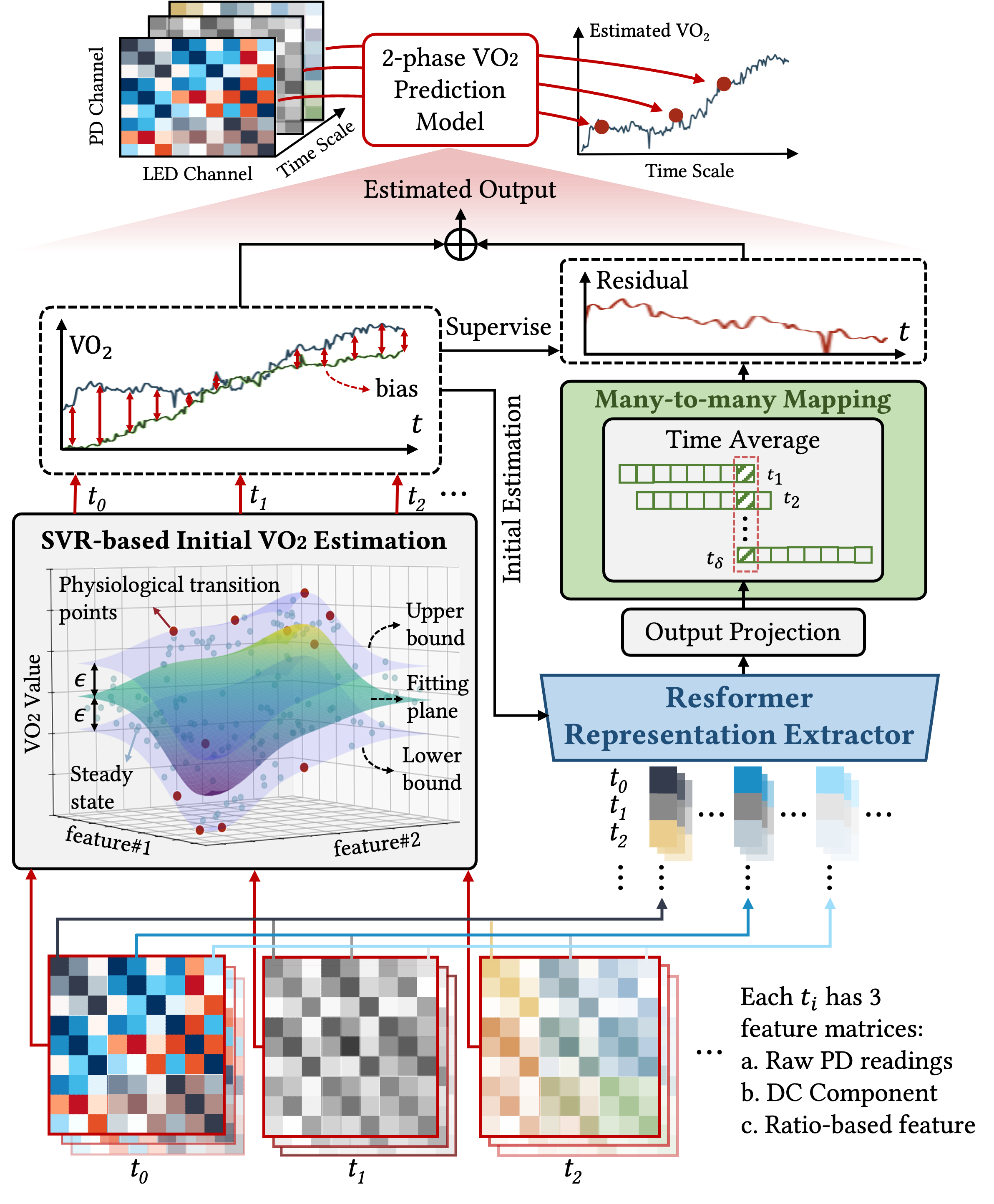}
    \vspace{-0.9cm}
    \caption{2-phase data-driven $\text{VO}\mathbf{_2}$ prediction.}
    \label{2-phase}
    \vspace{-0.7cm}
\end{figure}

\vspace{-0.05cm}
\subsubsection{SVR-based Initial $VO_2$ Estimation}
$\text{VO}_2$ estimation is a high-dimensional nonlinear regression problem due to multispectral sensing and complex light-tissue interactions. With limited samples and highly collinear features, SVR provides strong generalization through structural risk minimization~\cite{vapnik2013nature}. We use an RBF-kernel SVR to map the current multispectral feature vector, including raw PD responses, DC components, and ratio-based features, into an implicit high-dimensional feature space, where it learns the nonlinear relationship between spectral measurements and $\text{VO}_2$ and produces an initial $\text{VO}_2$ estimate. The $\epsilon$-insensitive loss improves robustness to instantaneous physiological fluctuations. Support vectors help characterize key transitions in the spectral-to-$\text{VO}_2$ mapping, while the RBF kernel enables local similarity matching across metabolic states.
As shown in Fig.\ref{2-phase}, the SVR performs pointwise estimation at each time point without using preceding or subsequent measurements as temporal inputs. During training, the model optimizes a regression hyperplane using an $\epsilon$-insensitive loss, where prediction errors smaller than $\epsilon$ are ignored. This formulation improves robustness to small measurement fluctuations while preventing overfitting to instantaneous physiological noise. During inference, projecting the input features onto the learned hyperplane produces the initial $\text{VO}_2$ estimate.

The effectiveness of the SVR-based model stems from two factors. First, samples outside the $\epsilon$-insensitive region become support vectors, which often correspond to physiological transition points such as exercise onset or peak $\mathrm{O}_2$ uptake. These samples define the key inflection points of the spectral-to-$\text{VO}_2$ relationship. Second, the RBF kernel measures similarity between samples using Euclidean distance, allowing predictions to be weighted by proximity to known support vectors. This mechanism enables the model to capture subtle spectral drift across metabolic states and distinguish underlying $\text{VO}_2$ variations.

\vspace{-0.2cm}

\begin{figure}[t]
\centering
    \includegraphics[width=0.31\textwidth]{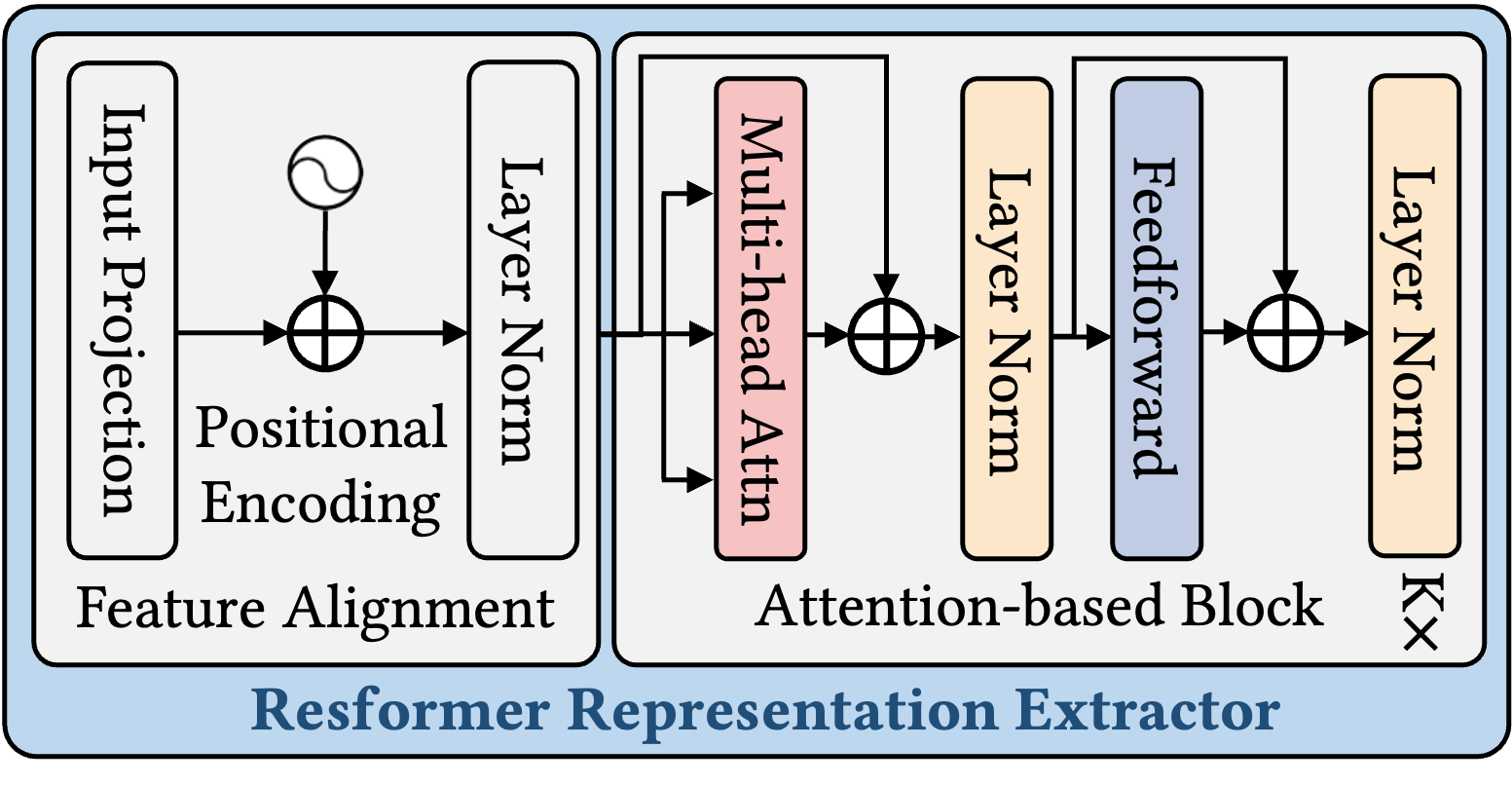}
    \vspace{-0.5cm}
    \caption{Resformer representation extractor comprises feature alignment and attention-based blocks.}
    \label{resformer}
    \vspace{-0.8cm}
\end{figure}

\subsubsection{Resformer-based Temporal Residual Correction}

While the SVR-based model establishes a nonlinear mapping between multispectral features and $\text{VO}_2$, it primarily relies on the distance between the current feature vector and the support vectors, rendering the prediction at each time point relatively independent. Furthermore, the exponential decay of the RBF kernel with increasing distance causes the model to favor the primary manifold where samples are most dense. This tendency may filter out meaningful nonlinear fluctuations in physiological signals, leading to lag or underfitting during abrupt changes in exercise intensity. Wavelet analysis decomposes signals into low-frequency global trends and high-frequency local features via orthogonal bases~\cite{daubechies1992ten}. Inspired by this, we design a Resformer-based residual learning mechanism.
Under the premise that the SVR provides an initial pointwise VO$_2$ estimate, Resformer is designed to learn systematic temporal residual patterns that cannot be captured by the first-stage SVR-based estimation. These residual patterns are shared across subjects and learned relative to a consistent first-stage SVR prediction reference.

Resformer performs temporal residual correction via multi-level attention fusion. Its core components include a representation extractor, an output projection, and a many-to-many mapping module (Fig.\ref{resformer}). For each temporal window, the input to the representation extractor includes the sequence of initial $\text{VO}_2$ estimates, raw PD responses, DC components, and ratio-based features.
An input projection first maps these features into a unified vector space, followed by positional encoding to incorporate temporal context. A stack of $K$ attention blocks then applies multi-head self-attention to compute correlations across time steps, followed by a feedforward network with residual connections to ensure gradient flow. The output projection compresses the representation into a residual sequence. Finally, each predicted residual is added to the corresponding initial SVR-based estimate to obtain the refined $\text{VO}_2$ prediction.

Resformer can model the temporal residuals by exploiting the temporal dependencies in VO$_2$-related physiological dynamics.
During exercise transitions, peripheral blood flow, tissue oxygenation, and systemic VO$_2$ exhibit different temporal kinetics~\cite{jones2013oxygen,de1991cardiac}, causing the current peripheral optical response to be temporally misaligned with systemic VO$_2$.
Furthermore, $\text{VO}_2$ exhibits long-range physiological dependencies, where the current metabolic state depends not only on immediate workload but also on accumu-lated metabolic activities over the preceding minutes~\cite{gaesser1984metabolic,mcardle2010exercise}. The self-attention mechanism captures these temporal dependencies by linking the current estimate with informative historical states. Multi-head attention further allows the model to capture short-term spectral fluctuations and longer-term metabolic trends across wavelength combinations.

\begin{figure}[t]
\centering
    \includegraphics[width=0.4\textwidth]{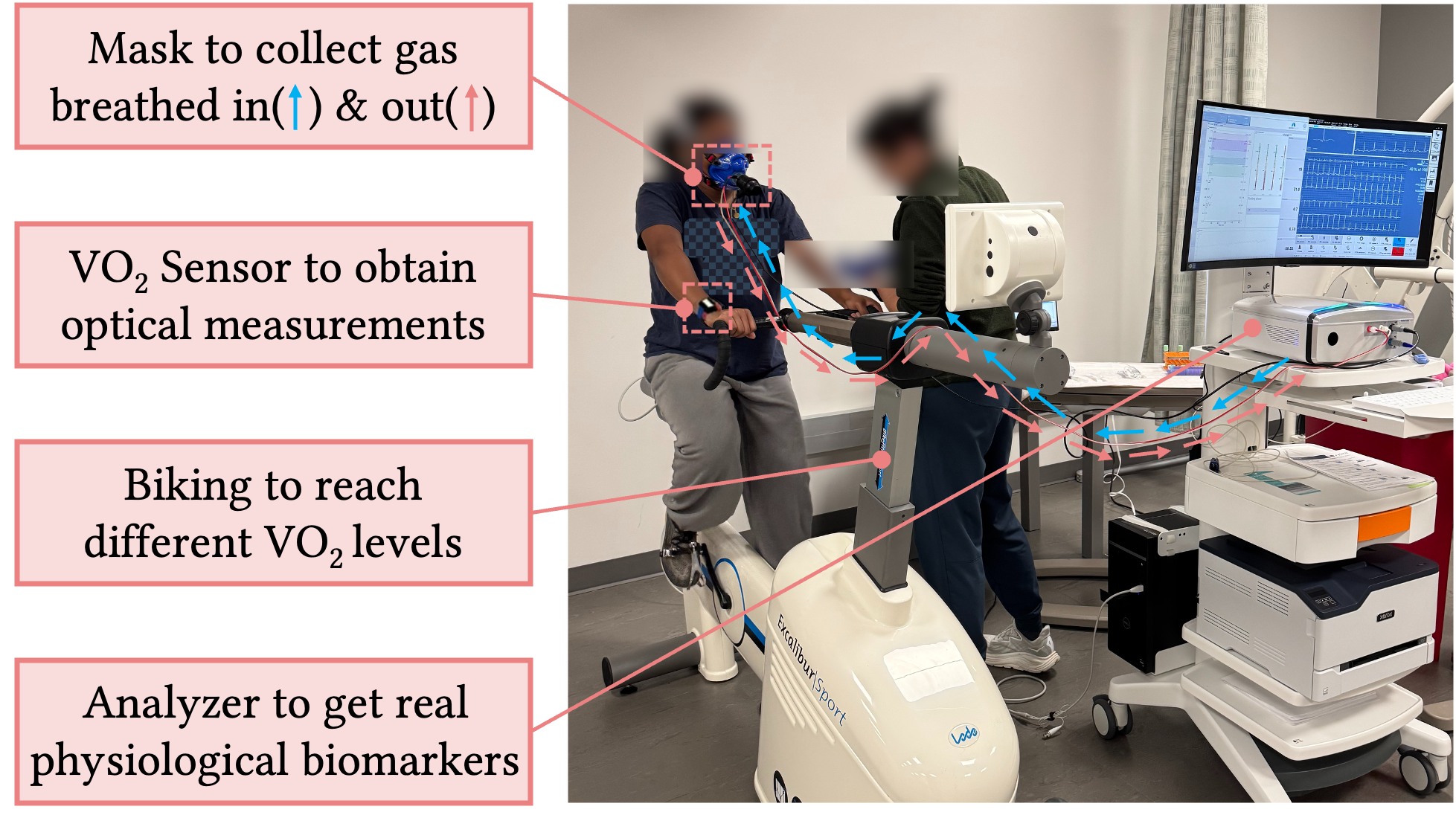}
    \vspace{-0.35cm}
    \caption{Incremental cycling $\text{VO}\mathbf{_2}$ max protocol.}
    \label{setups}
    \vspace{-0.8cm}
\end{figure}

For the model implementation, the input dimension is 662, which includes multispectral features and the initial SVR-based estimate. We set the representation dimension to 64, use 2 attention blocks with 8 attention heads, and adopt a 64-sample temporal window with a 1-sample sliding stride.
In addition, since a new multispectral measurement and pointwise SVR estimate are generated approximately every 5s, Resformer begins temporal correction after accumulating the initial 64-sample context, corresponding to approximately 320s. Then, the window advances by one sample, allowing the refined estimates to be updated when a new multispectral measurement becomes available, approximately every 5s. Due to the overlap of consecutive windows, the same timestamp can appear in multiple windows and receive multiple residual estimates. We aggregate these residual estimates for the same timestamp rather than averaging the final $\text{VO}_2$ estimates across adjacent timestamps to avoid over-smoothing. As subsequent measurements become available, an individual timestamp can continue to be refined for approximately 320s until it exits the sliding window. Once the pipeline operates steadily after initial context accumulation, one finalized estimate is produced when a new multispectral measurement becomes available, at approximately 5s cadence.

To ensure the fidelity of residual learning, we define a composite loss function across both time and frequency domains,
\vspace{-0.2cm}
\begin{equation}
\mathcal{L} = \mathcal{L}_{MSE} + \lambda \mathcal{L}_{freq}
\label{loss}
\vspace{-0.2cm}
\end{equation}
where $\mathcal{L}_{MSE}$ is the temporal mean square error, $\mathcal{L}_{freq}$ is the frequency-domain loss and can be mathematically stated as,
\vspace{-0.2cm}
\begin{equation}
\mathcal{L}_{freq} = \frac{1}{k} \sum_{f=0}^{k} | \bar{P}_f(\hat{y}) - \bar{P}_f(y) |
\label{loss_freq}
\vspace{-0.2cm}
\end{equation}
where $\hat{y}$ is the predicted residual, $y$ is the ground truth residual, $\bar{P}_f(\cdot)$ denotes the normalized power spectral density, and $k$ represents the cutoff frequency index. Since the $\text{VO}_2$ signal is concentrated in the low-frequency band (0-0.05Hz), this loss function compels the model to prioritize fitting the energy distribution of the $\text{VO}_2$ signal while suppressing high-frequency noise and optimizing temporal errors.

\vspace{-0.25cm}

\section{Evaluation}
    \label{Evaluation}
    \vspace{-0.1cm}
\subsection{Study Design}

\vspace{-0.05cm}

\begin{figure}[t]
\centering
\hspace{-0.5cm}
    \includegraphics[width=0.42\textwidth]{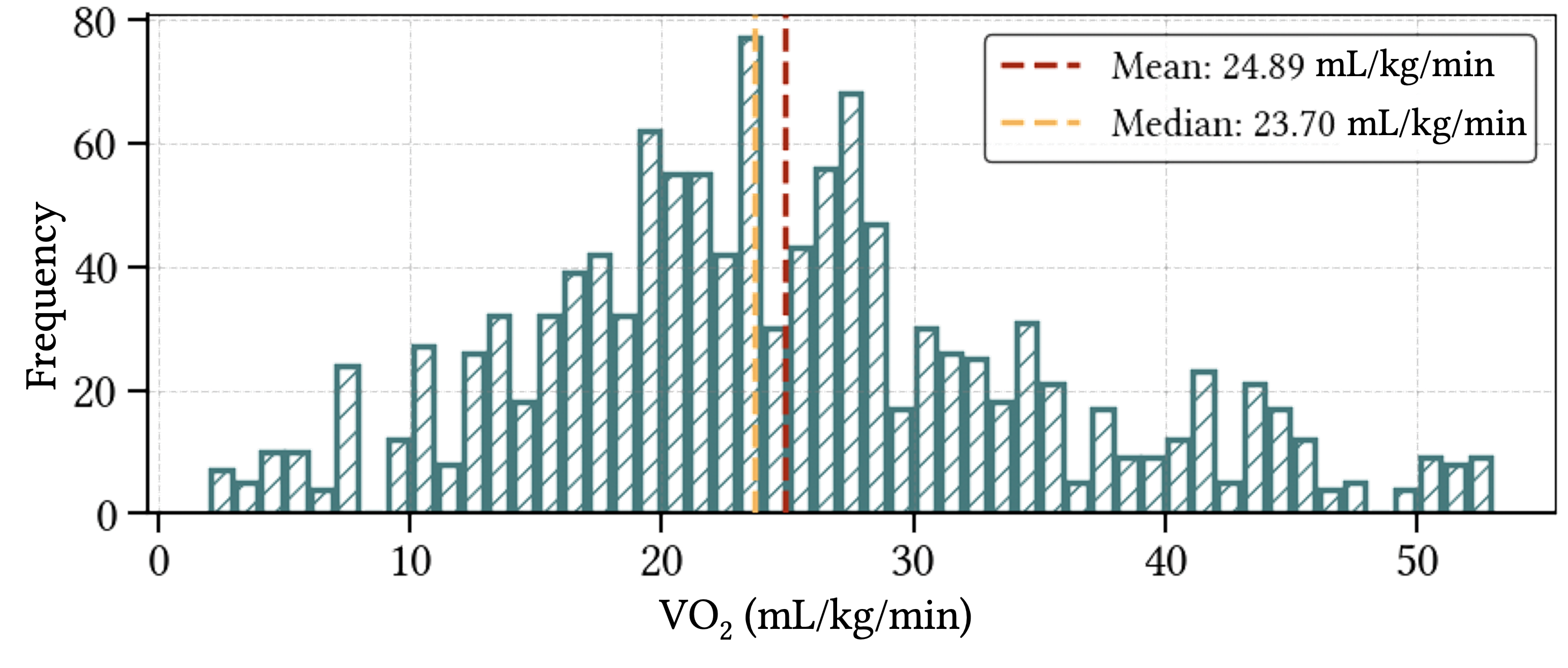}
    \vspace{-0.54cm}
    \caption{Wide distribution of collected $\text{VO}_2$ values.}
    \label{range}
    \vspace{-0.9cm}
\end{figure}

To validate the VO$_2$ptic system, we conducted an IRB-approved cardiopulmonary exercise testing (CPET) study to obtain ground-truth $\text{VO}_2$ dynamics alongside optical measurements.
We selected an incremental cycling protocol as a controlled physiological validation setting as it provides reliable reference VO$_2$ measurements over a broad and continuously changing metabolic range.
As shown in Fig.\ref{setups}, each subject performed the test on a calibrated ergometer with adjustable power. Subjects wore a metabolic measurement face mask connected to a Parvo Medics TrueOne® 2400 system, which recorded breath-by-breath gas exchange and provided continuous $\text{VO}_2$ ground truth.
The collected $\text{VO}_2$ values ranged from 3.5–53 mL/kg/min, with mean and median of 24.89 and 23.7 mL/kg/min (Fig.\ref{range}). For optical sensing, subjects wore the VO$_2$ptic hardware on the dorsal surface of the right wrist. %
All instrumentation underwent routine verification and initialization to ensure proper device operation, sensor connectivity, and signal quality before each visit. The test began at 50W and increased by 25W every 3 minutes until voluntary exhaustion or cadence failure. Eligible participants had BMI < 30kg/$\mathrm{m}^2$ and no conditions affecting exercise tolerance. Subjects fasted $\geq$ 10h, avoided caffeine for 12h, and refrained from alcohol and intense exercise for 24h before testing. In total, 7.7k high-quality VO$_2$ptic data samples were collected from 11 subjects (14 visits) aged 18–30 years.

\vspace{-0.3cm}

\subsection{Experimental Methodology}

\vspace{-0.05cm}

\subsubsection{LOSOCV-based Evaluation Framework}
For model training and evaluation, we employ a leave-one-subject-out cross-validation (\textbf{LOSOCV}) framework. For each round of LOSOCV, the data of one subject with all his visits serves as the test set, while the data of the remaining subjects serves as the training set. Both the SVR-and Resformer-based models are trained only using these training subjects, while the held-out subject and its labels are excluded from both training stages. The number of LOSOCV rounds equals that of subjects, and we reported the average $R^2$ and MAE across all rounds. This dataset division not only prevents data leakage by ensuring no data from the same subject appears in both the training and test sets, but also prevents the model from achieving high accuracy on some subjects at the expense of poor generalization on others.

\begin{figure*}[h]
    \begin{minipage}[h]{0.48\textwidth}
        \centering
        \includegraphics[width=0.79\textwidth]{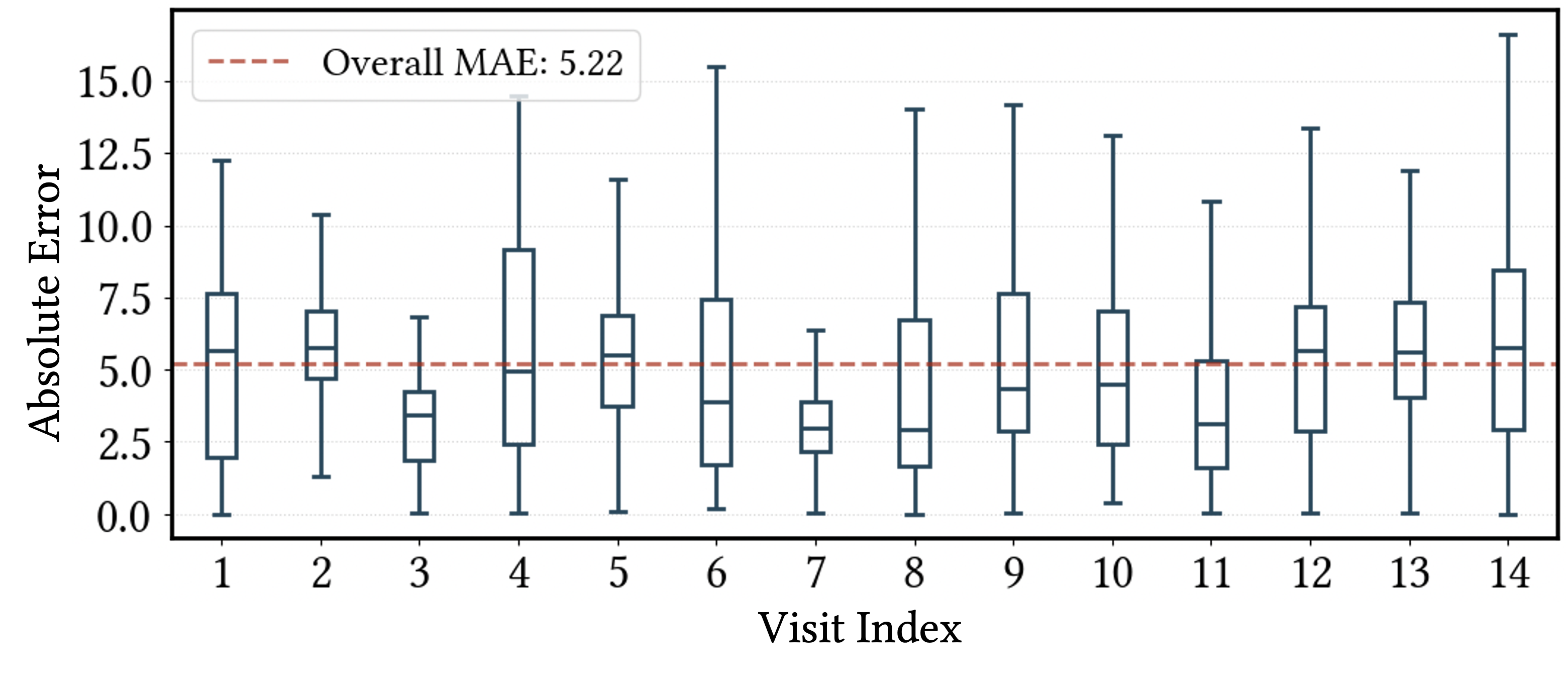}
        \vspace{-0.55cm}
        \caption{Overall perf. across all visits.}
        \label{overall_visit}
    \end{minipage}
    \begin{minipage}[h]{0.51\textwidth}
        \centering
        \includegraphics[width=0.79\textwidth]{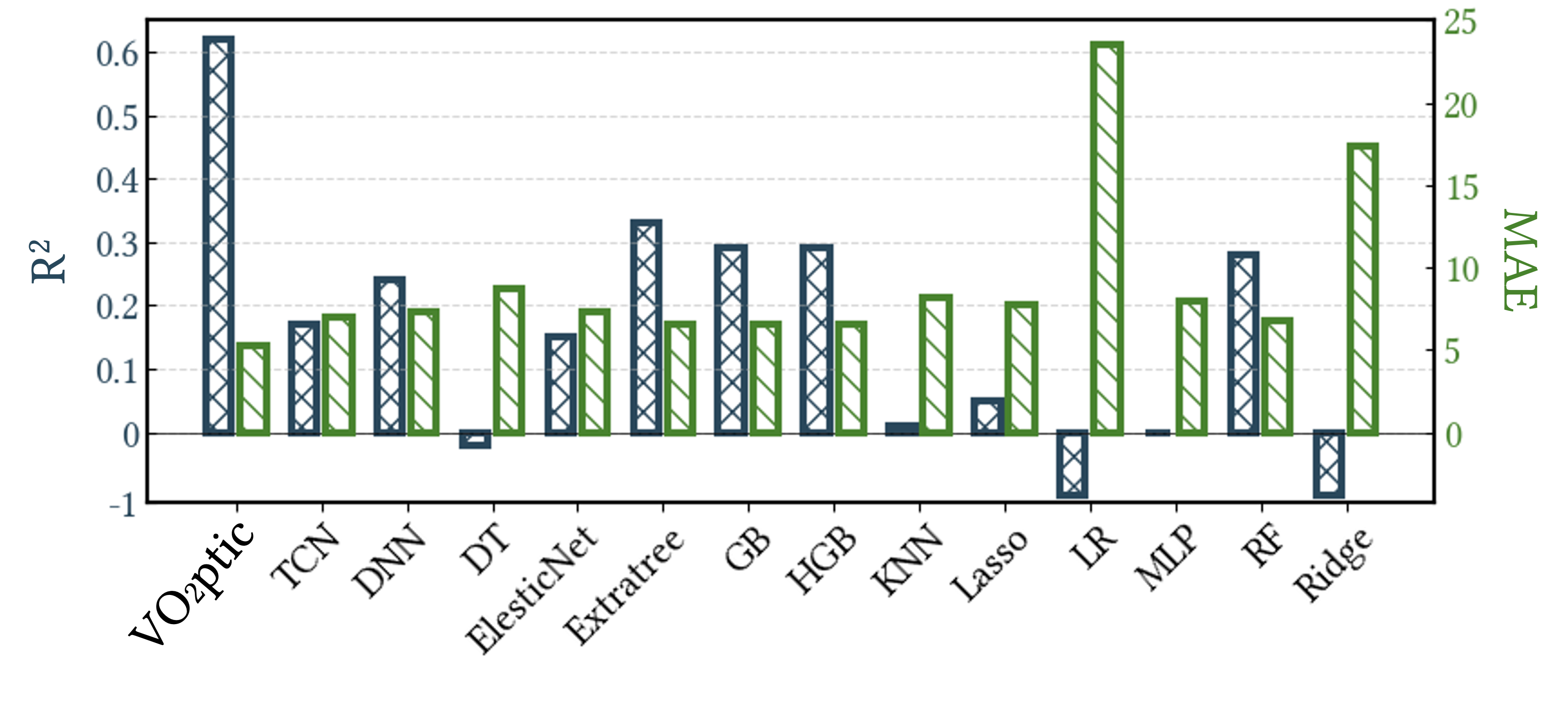}
        \vspace{-0.65cm}
        \caption{VO$\mathbf{_2}$ptic and baselines comparison.}
        \label{overall_r2_mae}
    \end{minipage}
    \vspace{-0.48cm}
\end{figure*}

\begin{figure*}[h]
    \begin{minipage}[h]{0.26\textwidth}
        \centering
        \includegraphics[width=0.88\textwidth]{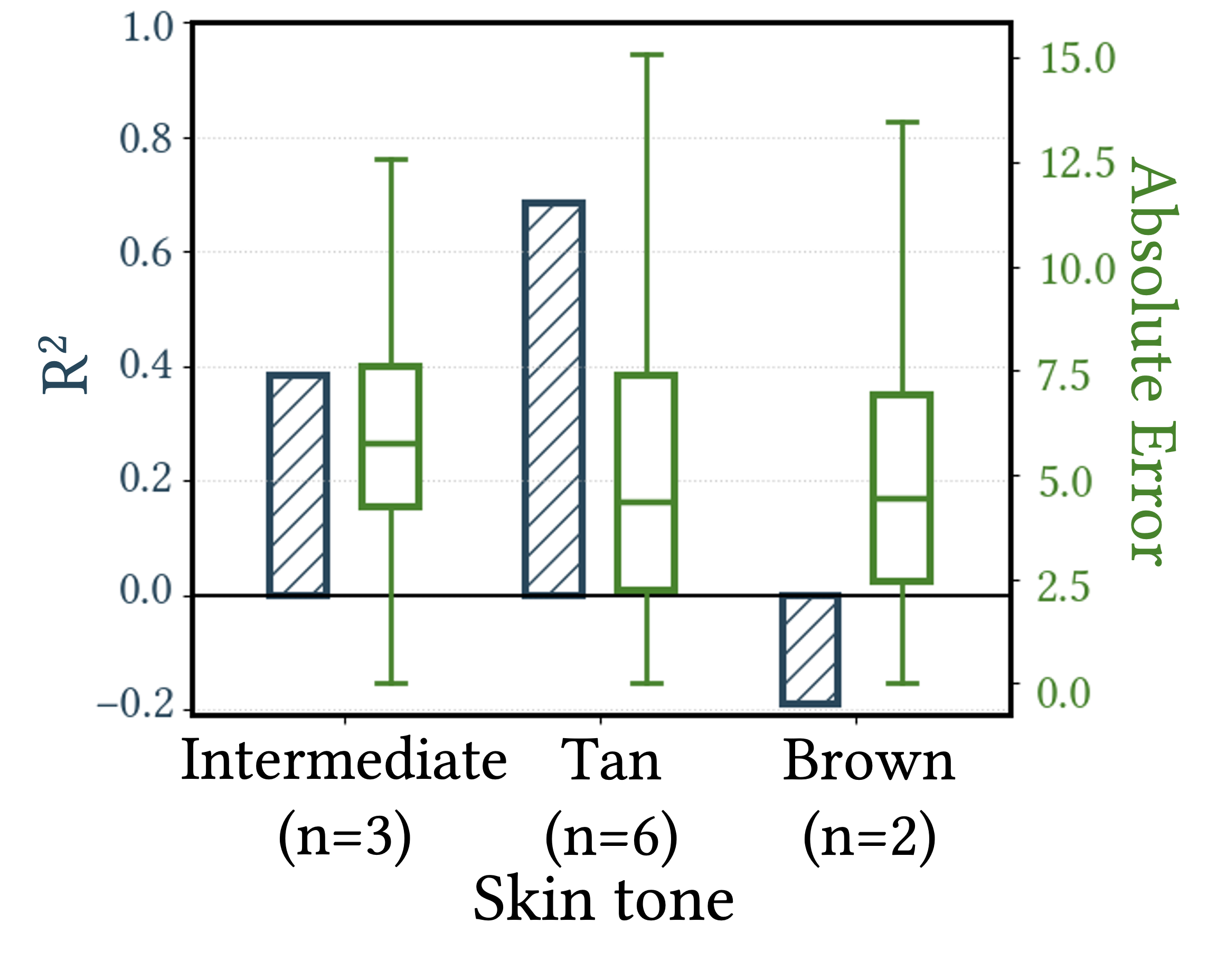}
        \vspace{-0.55cm}
        \caption{Perf. by skin tones}
        \label{rob_skin}
    \end{minipage}
    \begin{minipage}[h]{0.24\textwidth}
        \centering
        \includegraphics[width=0.85\textwidth]{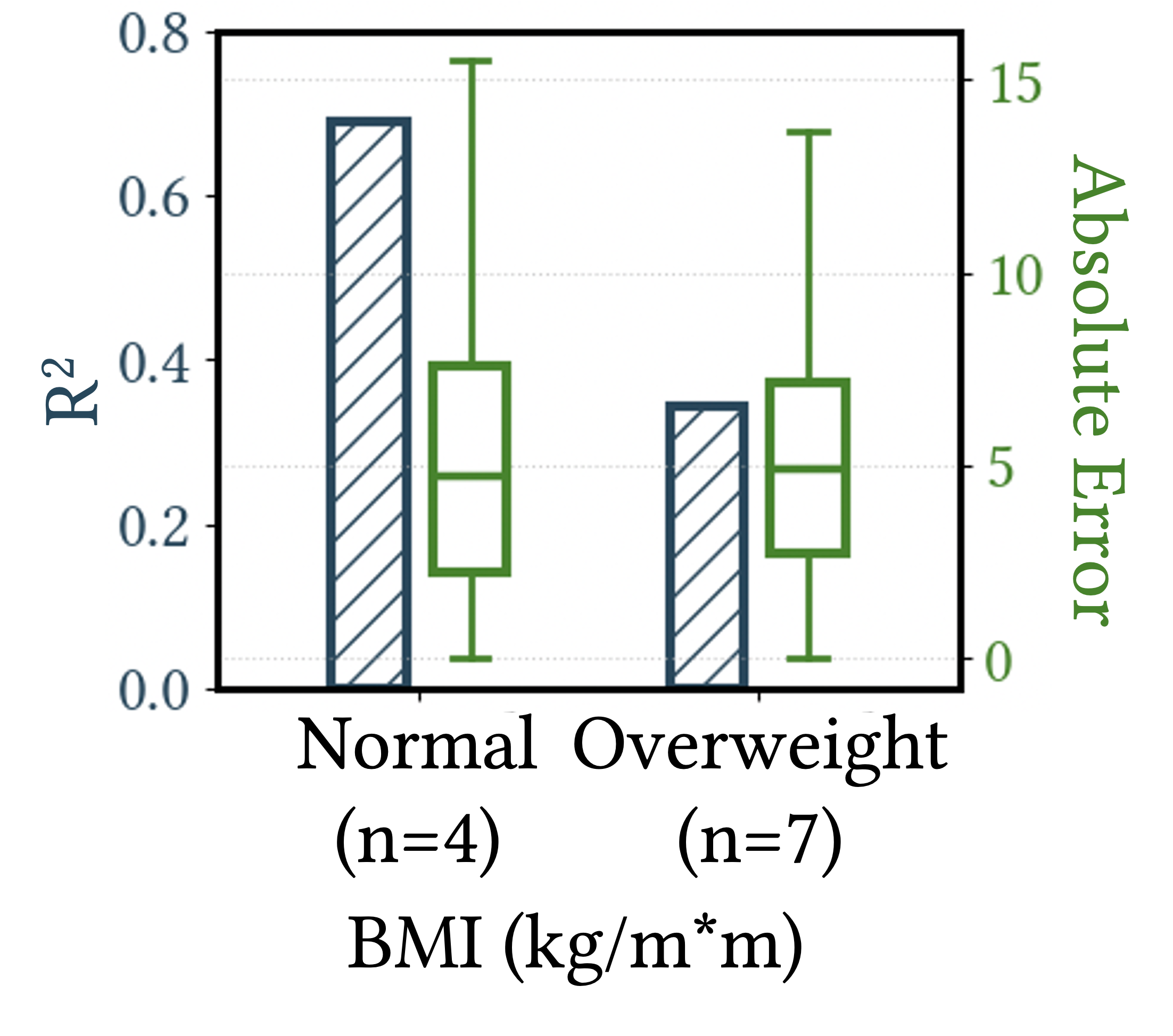}
        \vspace{-0.58cm}
        \caption{Perf. by BMIs}
        \label{rob_bmi}
    \end{minipage}
    \begin{minipage}[h]{0.24\textwidth}
        \centering
        \includegraphics[width=0.85\textwidth]{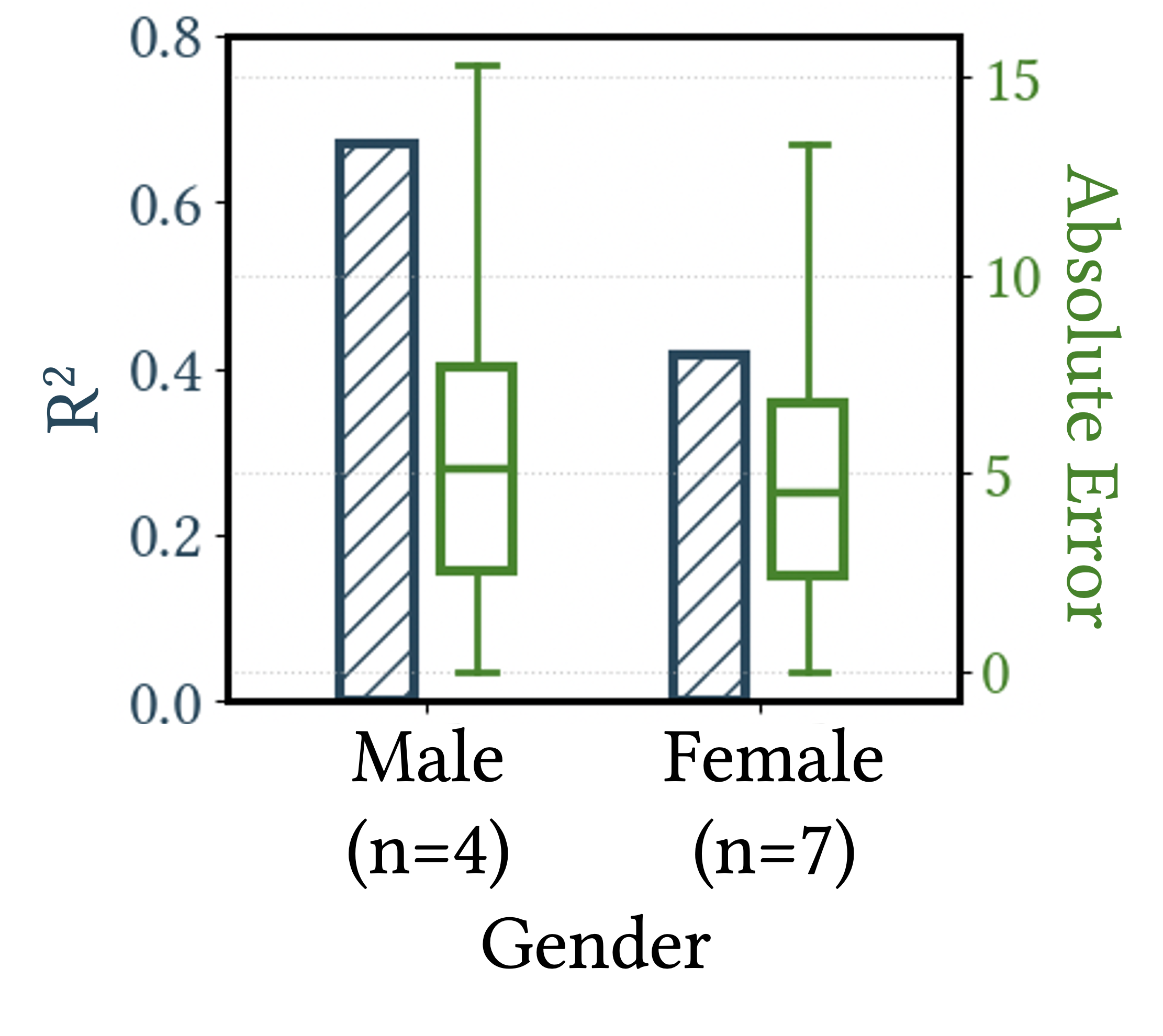}
        \vspace{-0.58cm}
        \caption{Perf. by genders}
        \label{rob_gen}
    \end{minipage}
    \begin{minipage}[h]{0.24\textwidth}
        \centering
        \includegraphics[width=0.85\textwidth]{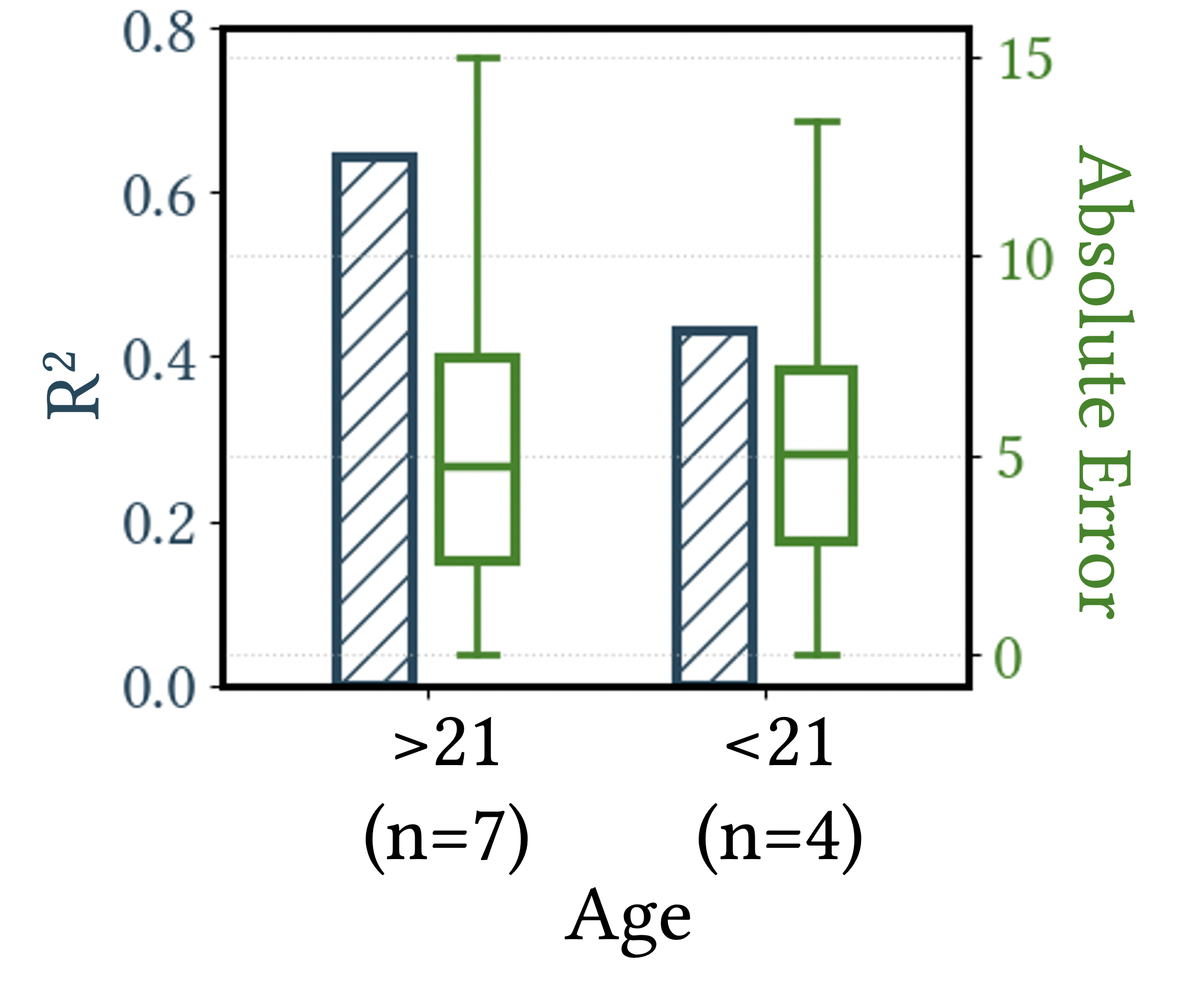}
        \vspace{-0.58cm}
        \caption{Perf. by ages}
        \label{rob_age}
    \end{minipage}
    \vspace{-0.6cm}
\end{figure*}

In each LOSOCV round, a single SVR-based model is fitted on the complete set of training subjects. The fitted model then generates initial pointwise $\text{VO}_2$ estimates for these training subjects, which are combined with the corresponding ground-truth $\text{VO}_2$ values to construct the residual targets.
The multispectral features, initial $\text{VO}_2$ estimates, and the constructed residual targets from the training subjects are then segmented into fixed-length sequences within each session, where no sequence crosses subject or session boundaries. The resulting sequences from all training subjects are pooled and partitioned randomly at the sequence level into the training set (80\%) for Resformer training and the validation set (20\%) for Resformer model selection.
The held-out subject is then processed by the trained SVR-Resformer pipeline only for evaluation.

Importantly, the prediction framework does not use cycling-specific variables, including ergometer workload, cadence, exercise stage, or activity labels, as model inputs. Instead, the prediction is totally based on the multispectral wrist measurements and their derived optical representations. This removes explicit dependence on predefined cycling-protocol variables from the model inputs.

The entire estimation module is implemented in Python and PyTorch and trained with a local 8-core CPU. We employ the Adam optimizer to update the parameters of Resformer. The learning rate and batch size are $1\times10^{-3}$ and 32.

\vspace{-0.2cm}

\subsubsection{Models for Comparison}
We compare the performance of our VO$_2$ptic with the following baseline machine learning models commonly used for physiological $\text{VO}_2$ estimation.

\noindent(1) \textit{TCN}~\cite{amelard_temporal_2021}: Leverages dilated causal convolutions to capture long-range temporal dependencies within time-series data.

\noindent(2) \textit{DNN}~\cite{spathis_longitudinal_2022}: Uses multiple hidden layers to extract hierarchical representations from high-dimensional input spaces.

\noindent(3) \textit{MLP}~\cite{akturk2014prediction}: Models nonlinear relationships between input features and predictions with fully connected structures.

\noindent(4) \textit{KNN}: Identifies and averages the labeled instances most similar to the input within the feature space for prediction.

\noindent(5) \textit{Tree-based Models}~\cite{hsiao2025machine}: Recursively partition the feature space into ensemble decision regions to handle nonlinear relationships. Random Forest (RF), Decision Tree (DT), Extra Trees, Gradient Boosting (GB), and HistGradientBoosting (HGB) are included.

\noindent(6) \textit{Linear Models}: Establish a proportional mapping between input features and output value. Linear Regression (LR), Ridge, Lasso, and ElasticNet are included.

\vspace{-0.2cm}

\subsubsection{Evaluation Metric}
Firstly, we aim to minimize the deviation between the estimated and real $\text{VO}_2$ values. Thus, we adopt \textbf{mean absolute error} (\textbf{MAE}, mL/kg/min) for performance comparison.
\vspace{-0.15cm}
\begin{equation}
    MAE = \frac{1}{N}\sum_{i=1}^{N}\left|\hat{x_i}-x_i\right|.
    \label{MAE}
    \vspace{-0.1cm}
\end{equation}
Besides, we also aim to measure the goodness-of-fit of a regression model and introduce $\bm{R^2}$ score.
\vspace{-0.1cm}
\begin{equation}
    R^2 = 1-\frac{\sum_{i=1}^N({x_i}-\hat{x_i})^2}{\sum_{i=1}^N(x_i-{\bar{x}})^2},
    \label{R2}
    \vspace{-0.1cm}
\end{equation}
where $N$ is the length of a test sequence $x$. $\hat{x_i}$ and $x_i$ represent the estimated and the real $\text{VO}_2$ level for the $i$-th element. $\bar{x}$ represents the average value of the real $\text{VO}_2$ level of the test sequence.

\vspace{-0.25cm}

\subsection{Overall Performance}
\vspace{-0.05cm}

Fig.\ref{overall_visit} shows the performance of VO$_2$ptic across all visits. The average $R^2$ and MAE are 0.62 and 5.22 mL/kg/min.
This MAE corresponds to approximately 1.48 METs (1 MET = 3.5~mL/kg/min~\cite{balke1960effect}).
In our incremental cycling protocol, ground-truth VO$_2$ spans 3.5-53~mL/kg/min (1.0-15.1 METs), while the average VO$_2$ change between adjacent 25-W workload stages is approximately 3.26~mL/kg/ min (0.93 MET). The observed error is small relative to the broad metabolic range covered by the protocol, while exceeding the average change induced by individual workload increments.

Additionally, the results show generally consistent estimation performance across most visits. Higher residuals in several visits typically coincide with rapid metabolic transitions during high-intensity intervals. This suggests that, while the Resformer effectively compensates for temporal residual patterns, rapid physiological transitions remain particularly challenging for VO$_2$ptic. Consistent with this observation, the median error of 4.80 mL/kg/min is lower than the average error, suggesting that a subset of measurements with larger errors increases the overall average error.

Fig.\ref{overall_r2_mae} and Fig.\ref{overall_cdf} compare VO$_2$ptic with other baselines for $\text{VO}_2$ estimation. Both results further demonstrate the effectiveness of VO$_2$ptic, which outperforms SOTA baselines by 0.45 in $R^2$ and 27\% in MAE.
This improvement is consistent with the complementary roles of comprehensive multispectral features, SVR-based nonlinear initial estimation, and Resformer-based temporal residual correction across changing metabolic states.

\vspace{-0.2cm}

\subsubsection{Effectiveness across Demographic Factors}
VO$_2$ptic is further evaluated across 4 demographic factors, namely skin tone, BMI, gender, and age (Fig.\ref{rob_skin}-\ref{rob_age}). For each factor, the participant-level performances are aggregated within corresponding subgroups. Given the limited number of subjects, these analyses are exploratory participant-level observations rather than population-level demographic conclusions. Overall, MAEs remain relatively stable, while $R^2$ displays some sensitivity across demographic factors.

As for skin tone, VO$_2$ptic achieves the highest $R^2$ in the tan group, followed by the intermediate group, while the brown group exhibits a negative $R^2$. However, the skin tone subgroups contain only 6, 3, and 2 subjects. These differences are only observations within the current cohort rather than evidence of a systematic skin tone effect.
As for BMI, VO$_2$ptic achieves a higher $R^2$ in the normal group than in the overweight group. This trend might be partly influenced by the thickened subcutaneous fat layer in overweight individuals, which could potentially enhance the light-scattering effect, thereby reducing the relative prominence of metabolism-related optical changes.
As for gender, VO$_2$ptic achieves a higher $R^2$ in males than in females. We hypothesize that this variance could be associated with anatomical differences at the wrist.
For instance, females typically possess a higher percentage of subcutaneous adipose tissue and smaller wrist size even within similar BMI ranges. These anatomical differences may change tissue scattering and optical path characteristics, which might partially affect the Hb-related absorption signatures across the spectrum.
As for age, VO$_2$ptic achieves a higher $R^2$ in adults over 21 than in the younger cohort. This observation remains confounded by the fact that the younger group in this study is predominantly composed of overweight individuals. The higher BMI distribution may contribute to the observed difference, while age-related variations in skin composition
could also affect optical scattering. But the current cohort is insufficient to disentangle these effects.
Thus, further validation with a larger and more diverse population is required to determine if these observed differences persist at the population level.

\vspace{-0.1cm}

\vspace{-0.1cm}

\subsubsection{Feature Significance Analysis}

\begin{figure}[t]
\centering
\hspace*{-0.3cm}
    \includegraphics[width=0.46\textwidth]{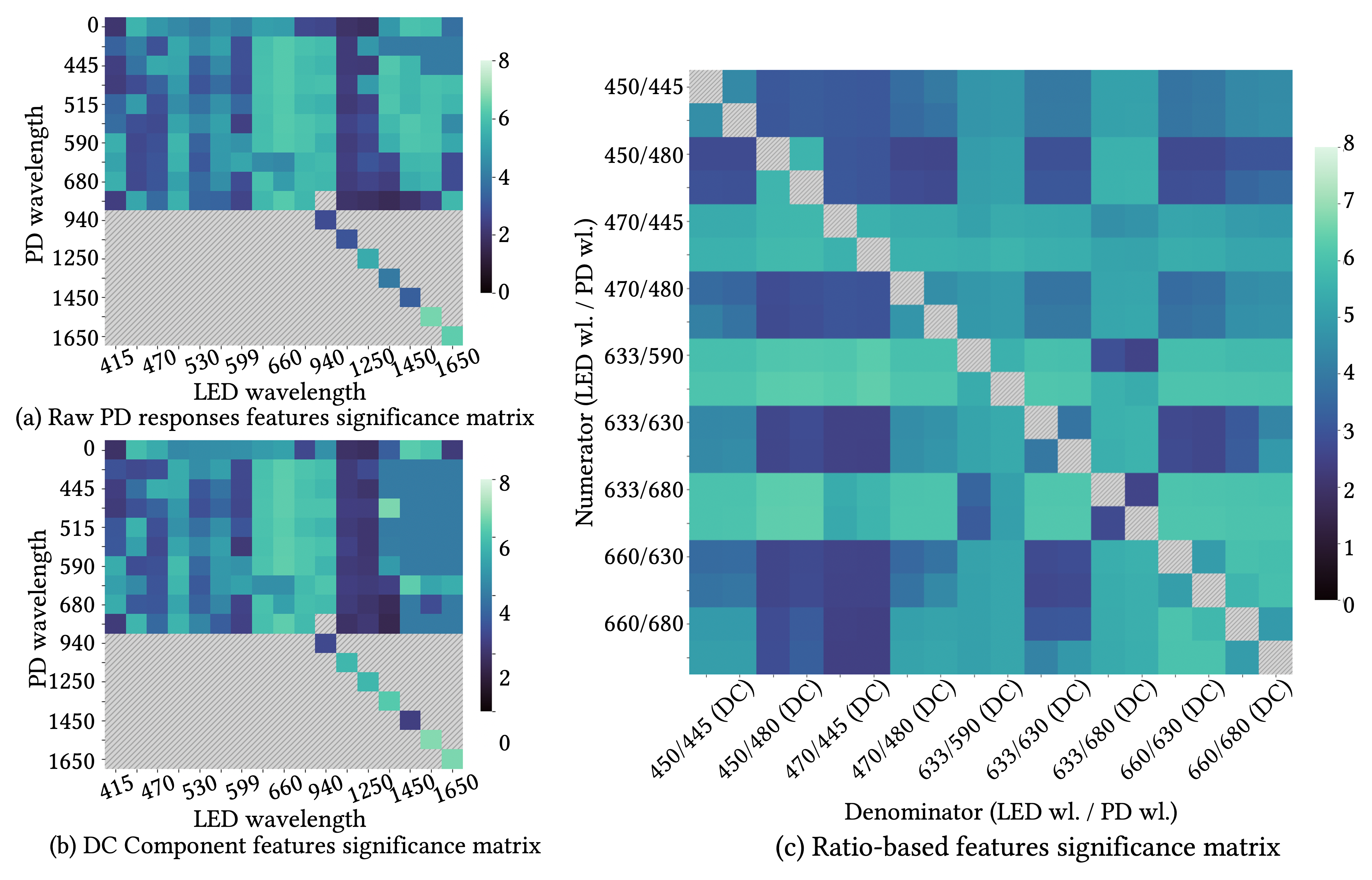}
    \vspace{-0.5cm}
    \caption{Feature significance heatmap.}
    \label{significance_heatmap}
    \vspace{-0.6cm}
\end{figure}

We further analyze the significance of the raw PD responses, DC components, and ratio-based features used for $\text{VO}_2$ estimation in Fig.\ref{significance_heatmap}.
The results show that all input features contribute collectively to $\text{VO}_2$ estimation, where the blue and red spectral regions play a predominant role. In the raw response and DC component feature matrices, the blue-light region, characterized by its shallow penetration, captures superficial optical responses that are sensitive to individual skin characteristics and melanin content~\cite{wang2007biomedical}. The red-light region provides the most sensitive observation of hemoglobin dynamics~\cite{webster1997design}. Notably, red-light ratio features exhibit the highest significance, suggesting that rela-tive spectral contrasts effectively emphasize oxygenation-related changes while suppressing common-mode interference. %

\vspace{-0.2cm}

\subsection{Ablation Study}

\subsubsection{Impact of Spectral Configuration}

To evaluate the practical effect of different spectral configurations and differentiate VO$_2$ptic from conventional narrower-band optical sensing, we conduct a systematic spectral-configuration ablation experiment. Beyond the full 17-wavelength setting, we evaluate four representative reduced configurations, namely (1) the visible wavelength range, (2) the infrared wavelength range, (3) the conventional PPG-based wavelength range, and (4) the blue and red bands.

As summarized in Table \ref{trade_off}, the full 17-wavelength configuration achieves the best VO$_2$ estimation performance among all evaluated configurations, while maintaining a measured sensing power of 29mW. Although this configuration has the highest input feature dimensionality, the broader accessible spectral range provides complementary wavelength-dependent optical contrasts that are unavailable to narrower-band configurations, which may contribute to its substantially better estimation performance. Importantly, the increased spectral complexity does not lead to a proportional increase in sensing power. The IR-only configuration consumes 26mW, whereas the visible, PPG-based, and blue and red ones each consume 74mW. This difference arises because the visible PD has more readout channels than the IR PD, and visible LEDs also consume more power than IR LEDs. Moreover, as only one LED is active at a time and all configurations use the same LED switching rate, the average sensing power of these three remains similar despite different numbers of active wavelengths. The full-spectrum configuration combines both visible and IR bands and consequently maintains an intermediate sensing power.
Notably, the reported sensing power excludes the power of additional system components, such as the MCU and Bluetooth radio.
Overall, the full-spectrum setup provides the best performance and modest sensing-power overhead, even though it incurs higher feature complexity.

\begin{table}
\caption{Spectral configuration trade-off}
\vspace{-0.41cm}
\setlength{\tabcolsep}{1mm}
\renewcommand{\arraystretch}{0.05}{
\begin{tabular}{C{1.4cm}|C{1.45cm}C{1.15cm}C{0.65cm}C{0.65cm}C{1.9cm}}
\toprule[1pt]
Band & \# of Active & Feature & \multicolumn{2}{c}{Perf.} & Sensing Power \\
Setups & LED Wls. & Dim. & \multicolumn{1}{c|}{R$^2$}  & MAE & Consumption \\
\midrule[0.5pt]
VO$_2$ptic & 17 & 661 & 0.62 & 5.22 & 29 mW\\
\midrule[0.5pt]
Visible & 9 & 471 & 0.35 & 6.60 & 74 mW\\
\midrule[0.5pt]
IR & 8 & 31 & 0.09 & 7.80 & 26 mW\\
\midrule[0.5pt]
PPG-based & 7 & 129 & -0.06 & 8.43 & 74 mW\\
\midrule[0.5pt]
Blue+Red & 4 & 349 & 0.17 & 7.62 & 74 mW\\
\bottomrule[1pt]
\end{tabular}
\label{trade_off}}
\vspace{-0.6cm}
\end{table}

Physically, the performance advantage of the full-spectrum configuration is also consistent with wavelength-dependent optical transport within skin tissue. Shorter wavelengths possess shallower penetration depths and are sensitive to superficial microvascular dynamics and scattering-dominated structural responses in upper tissue layers.
Longer wavelengths penetrate deeper and provide distinct sensitivity to the wavelength-dependent absorption of Hb and other constituents.
The broadband configuration enables the subsequent model to leverage heterogeneous optical responses spanning multiple tissue depths and spectral sensitivities. Such spectral diversity is substantially more limited in other configurations.

\begin{figure*}[t]
    \centering
    \begin{minipage}[t]{0.32\textwidth}
        \centering
        \includegraphics[width=0.91\textwidth]{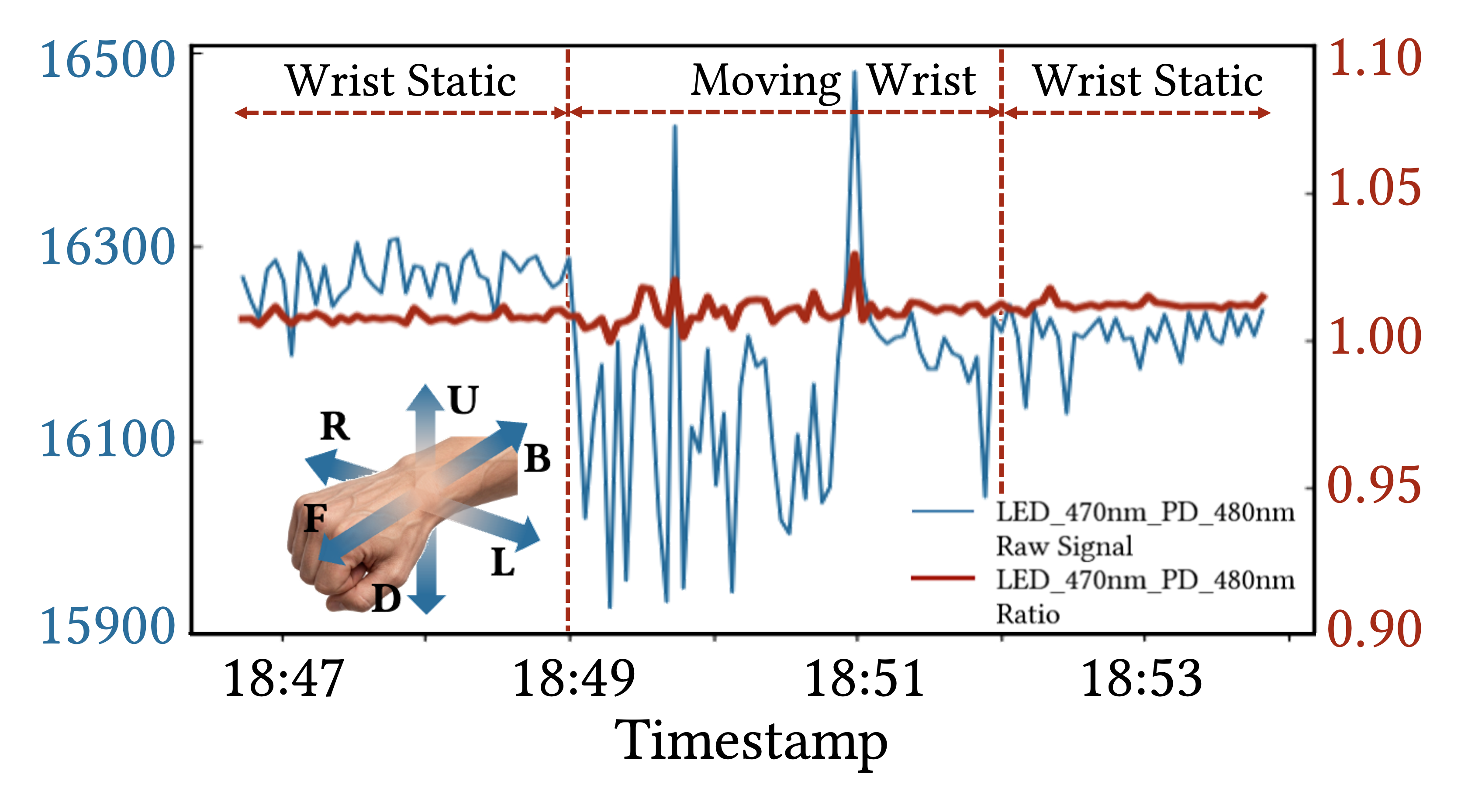}
        \vspace{-0.6cm}
        \caption{Signal comparison of wrist displacement test between w./ and w./o ratio.}
        \label{motion_wrist_displacement}
    \end{minipage}
    \hspace{0.01cm}
    \begin{minipage}[t]{0.33\textwidth}
        \centering
        \includegraphics[width=0.9\textwidth]{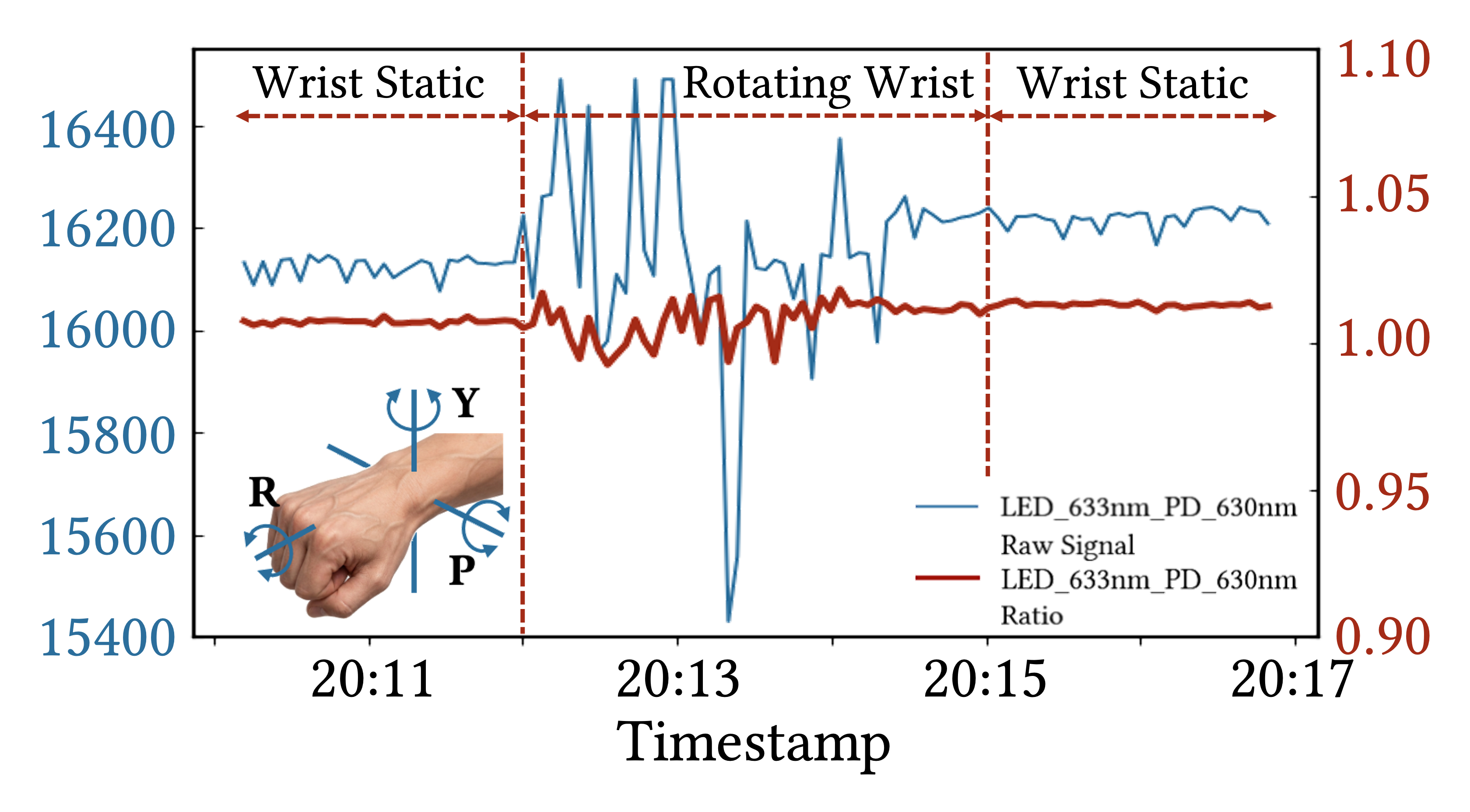}
        \vspace{-0.6cm}
        \caption{Signal comparison of wrist rotation test between w./ and w./o ratio.}
        \label{motion_wrist_rotation}
    \end{minipage}
    \hspace{0.01cm}
    \begin{minipage}[t]{0.33\textwidth}
        \centering
        \includegraphics[width=0.9\textwidth]{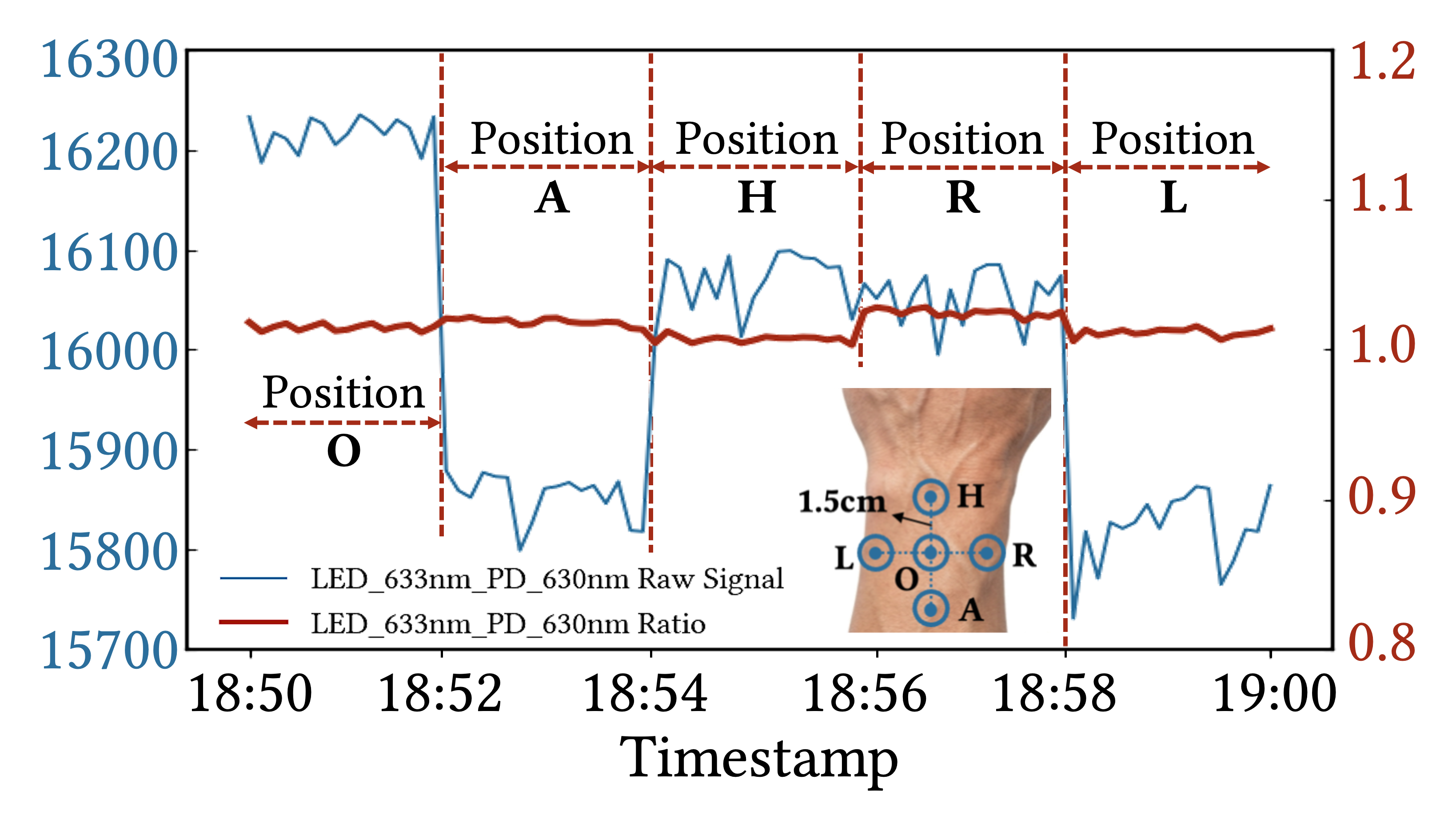}
        \vspace{-0.6cm}
        \caption{Signal comparison of device displacement test between w./ and w./o ratio.}
        \label{motion_device_displacement}
    \end{minipage}
    \vspace{-0.6cm}
\end{figure*}

\begin{figure*}
    \hspace*{-0.4cm}
    \includegraphics[width=1\linewidth]{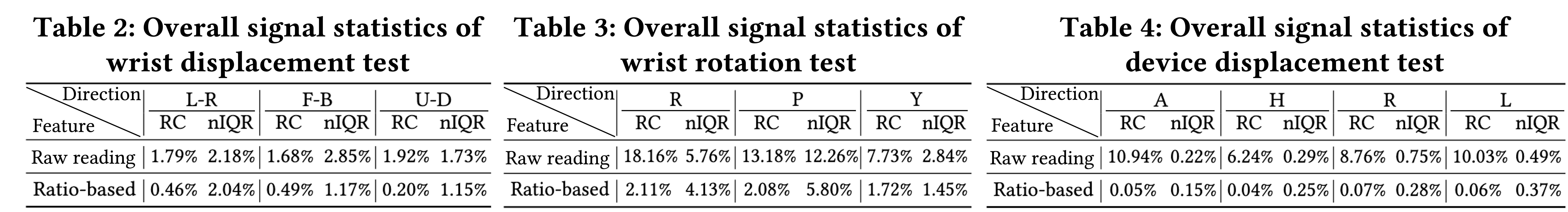}
    \label{motion_statistics_table}
    \vspace{-0.6cm}
\end{figure*}

\vspace{-0.25cm}

\subsubsection{Impact of Ratio-based Features}
To verify the foundational contribution of our physics-informed ratio-based feature, we first evaluate the overall model performance across with- and without-ratio configurations.
The without-ratio setting only achieves an $R^2$ of 0.32 and an MAE of 6.78~mL/kg/min, while the with-ratio setting improves $R^2$ by 0.3 and reduces MAE by 23\%.
This underscores that the ratio design is not a marginal feature engineering enhancement but a critical prerequisite for successful physiological modeling. Moreover, the current implementation generates 306 ratio-based features, but they are highly structured and strongly correlated due to shared spectral channels and underlying physiological constraints, resulting in substantially lower effective dimensionality than 306 fully independent degrees of freedom.

To further examine the role of ratio-based features, we conduct three controlled sensing-condition tests, including wrist displacement, wrist rotation, and device displacement. All tests are performed while the subject remains at rest to avoid systematic VO$_2$ variations induced by exercise and to isolate the effect of sensing-condition perturbations. The wristband buckle position is kept unchanged throughout all tests to maintain consistent strap tightness. For the wrist displacement and rotation tests, the subject first remains static for 3min, performs the prescribed wrist motion for 3min, and then remains static again for another 3min. During wrist displacement, the wrist is translated back and forth for 1min along each of the left-right (L-R), front-back (F-B), and up-down (U-D) directions. During wrist rotation, the wrist is rotated for 1min around each of the roll (R), pitch (P), and yaw (Y) axes. For the device-displacement test, the device is first kept at the original position (O) and then displaced to four additional positions toward the upper arm/shoulder (A), toward the hand (H), and to the right (R) and left (L) of the original position. Each displaced position is offset by 1.5cm from the original position, which is measured by the displacement of the geometric center of the PCB. A 2-min static signal without any wrist motion is collected at each position.

Figs.\ref{motion_wrist_displacement} to \ref{motion_device_displacement} show the representative channels to illustrate how the raw readings and ratio-based features behave under these controlled perturbations. The raw PD responses exhibit pronounced motion-induced excursions during wrist displacement and rotation, as well as clear level shifts when the sensing device is moved away from its original location. In contrast, the corresponding ratio-based features remain substantially more stable around their reference levels. Rather than a generic signal denoiser, the ratio design suppresses common-mode motion-induced optical variations across paired measurements, thereby reducing the sensitivity of the representation to changes in sensor-skin geometry and sensing location.

\begin{figure*}[t]
    \centering
    \begin{minipage}[t]{0.26\textwidth}
        \centering
        \includegraphics[width=0.95\textwidth]{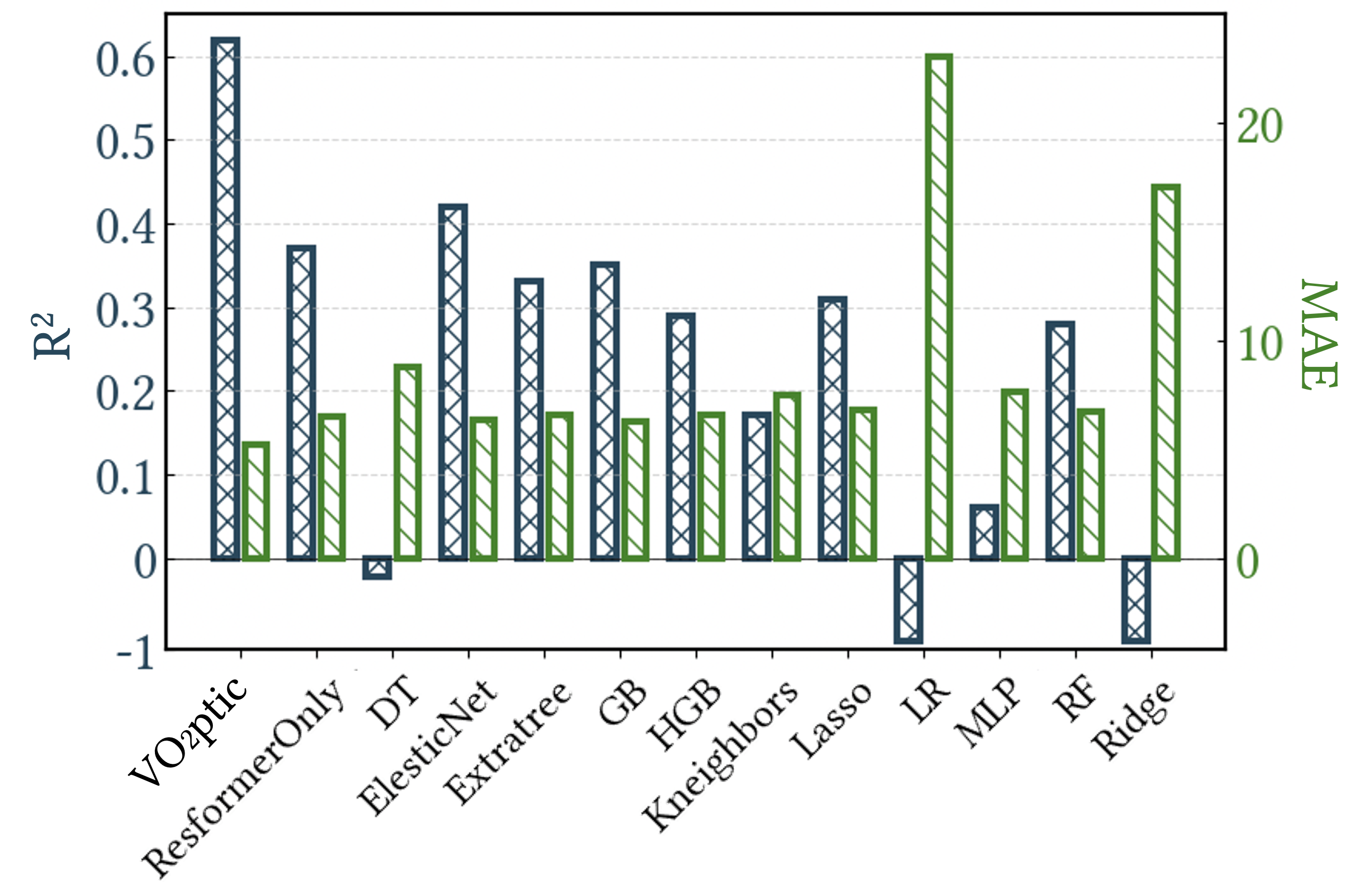}
        \vspace{-0.55cm}
        \captionsetup{width=0.95\linewidth}
        \caption{Comparison of SVR-based and replaced models.}
        \label{Ablation_SVR_bar}
    \end{minipage}
    \begin{minipage}[t]{0.24\textwidth}
        \centering
        \includegraphics[width=0.95\textwidth]{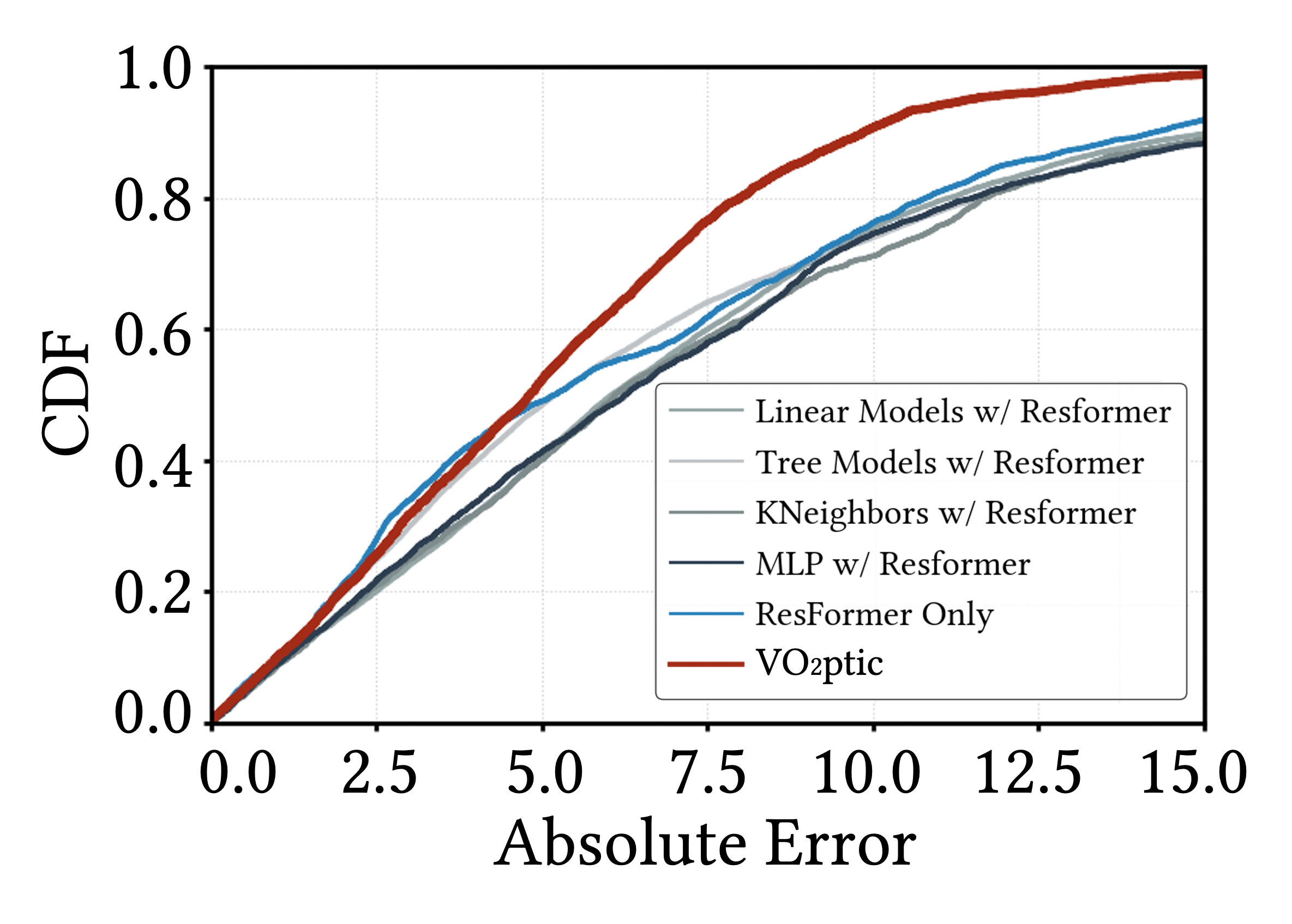}
        \vspace{-0.55cm}
        \captionsetup{width=0.95\linewidth}
        \caption{Impact of SVR-based model in CDF.}
        \label{Ablation_SVR_cdf}
    \end{minipage}
    \begin{minipage}[t]{0.23\textwidth}
        \centering
        \includegraphics[width=0.95\textwidth]{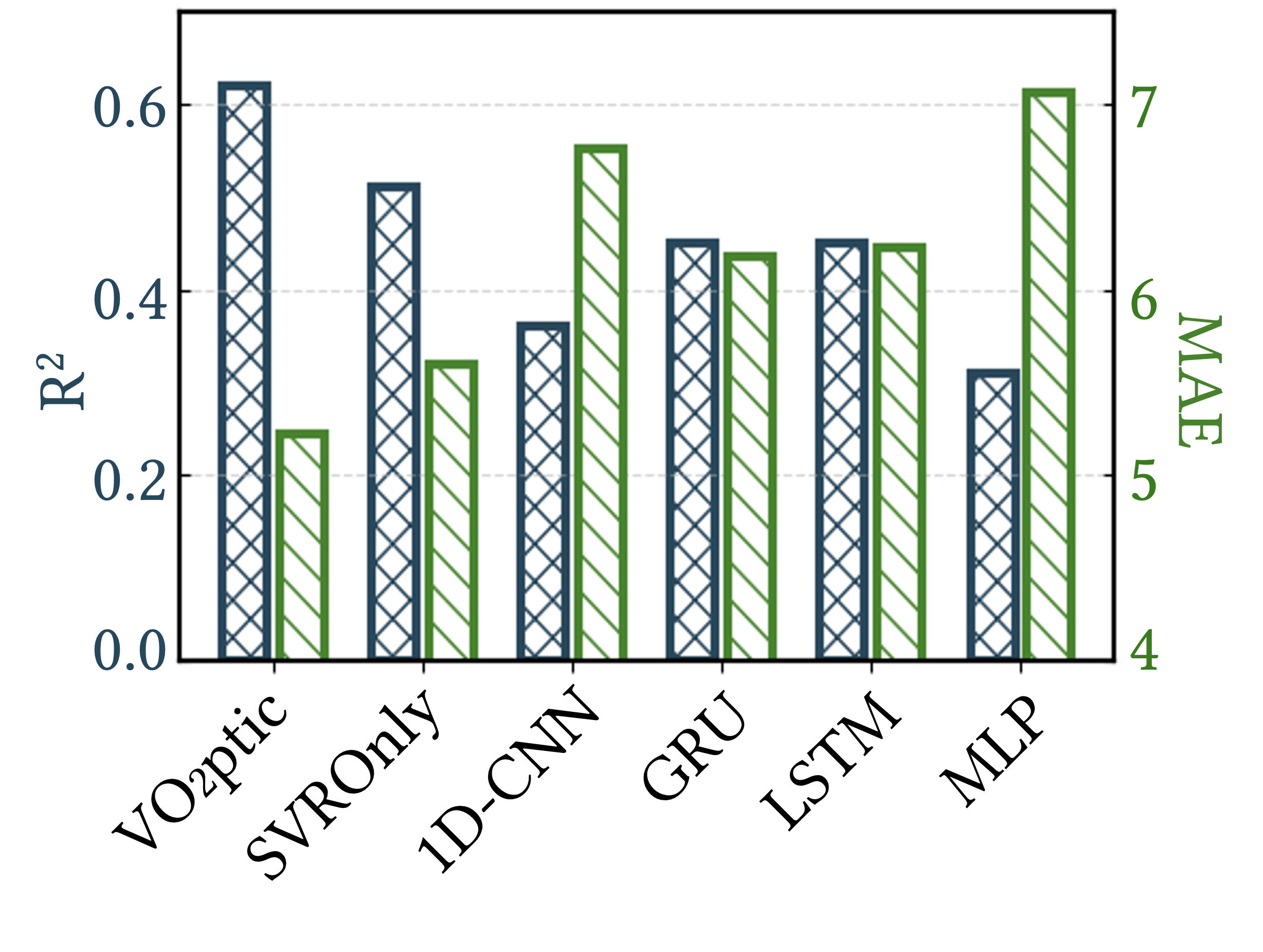}
        \vspace{-0.55cm}
        \caption{Comparison of Resformer and replaced models.}
        \label{Ablation_transformer_bar}
    \end{minipage}
    \begin{minipage}[t]{0.25\textwidth}
        \centering
        \includegraphics[width=0.95\textwidth]{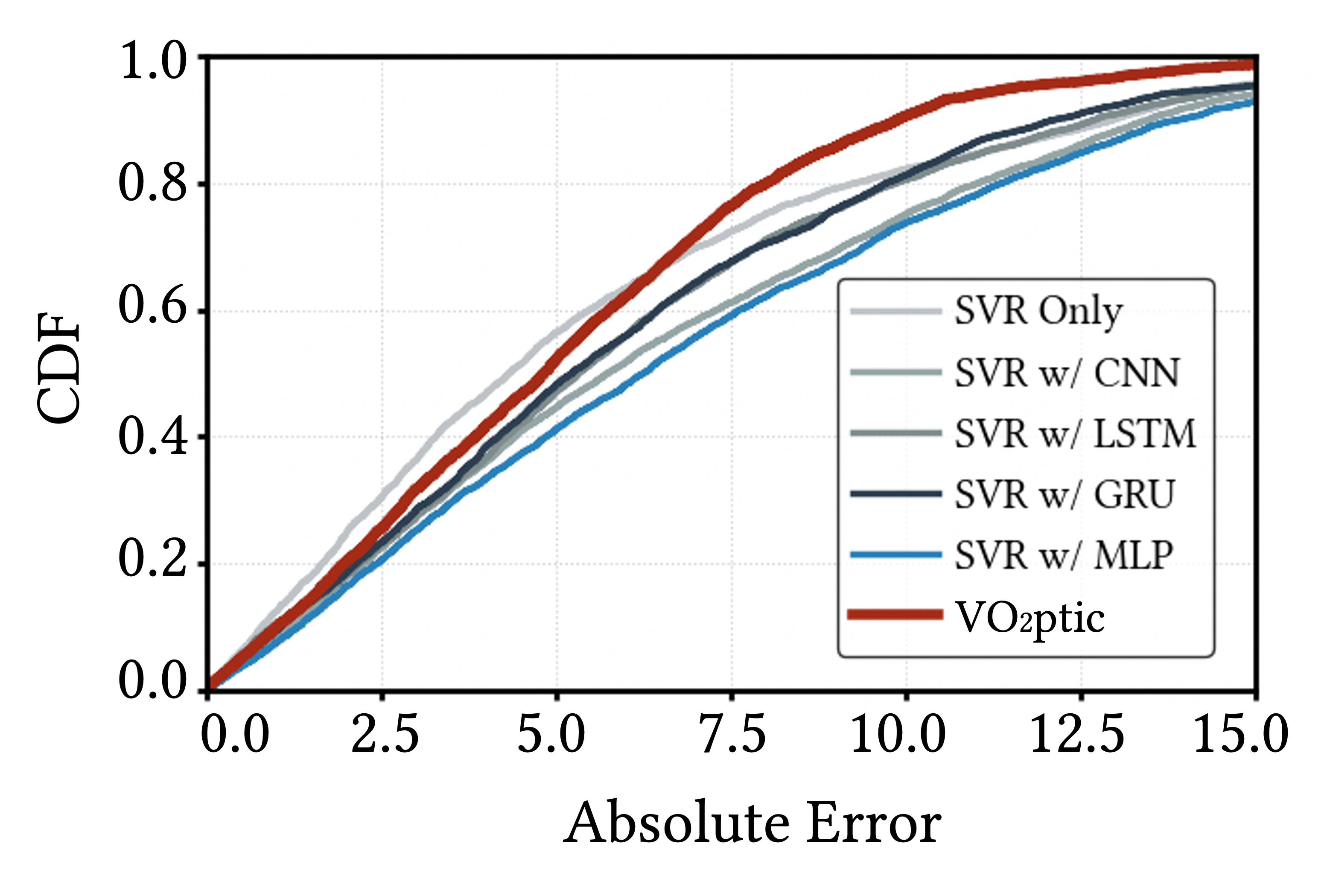}
        \vspace{-0.55cm}
        \captionsetup{width=0.95\linewidth}
        \caption{Impact of Resformer design in CDF.}
        \label{Ablation_transformer_cdf}
    \end{minipage}
    \vspace{-0.52cm}
\end{figure*}

\begin{figure}[t]
    \centering
    \begin{minipage}[t]{0.22\textwidth}
        \centering
        \includegraphics[width=0.92\textwidth]{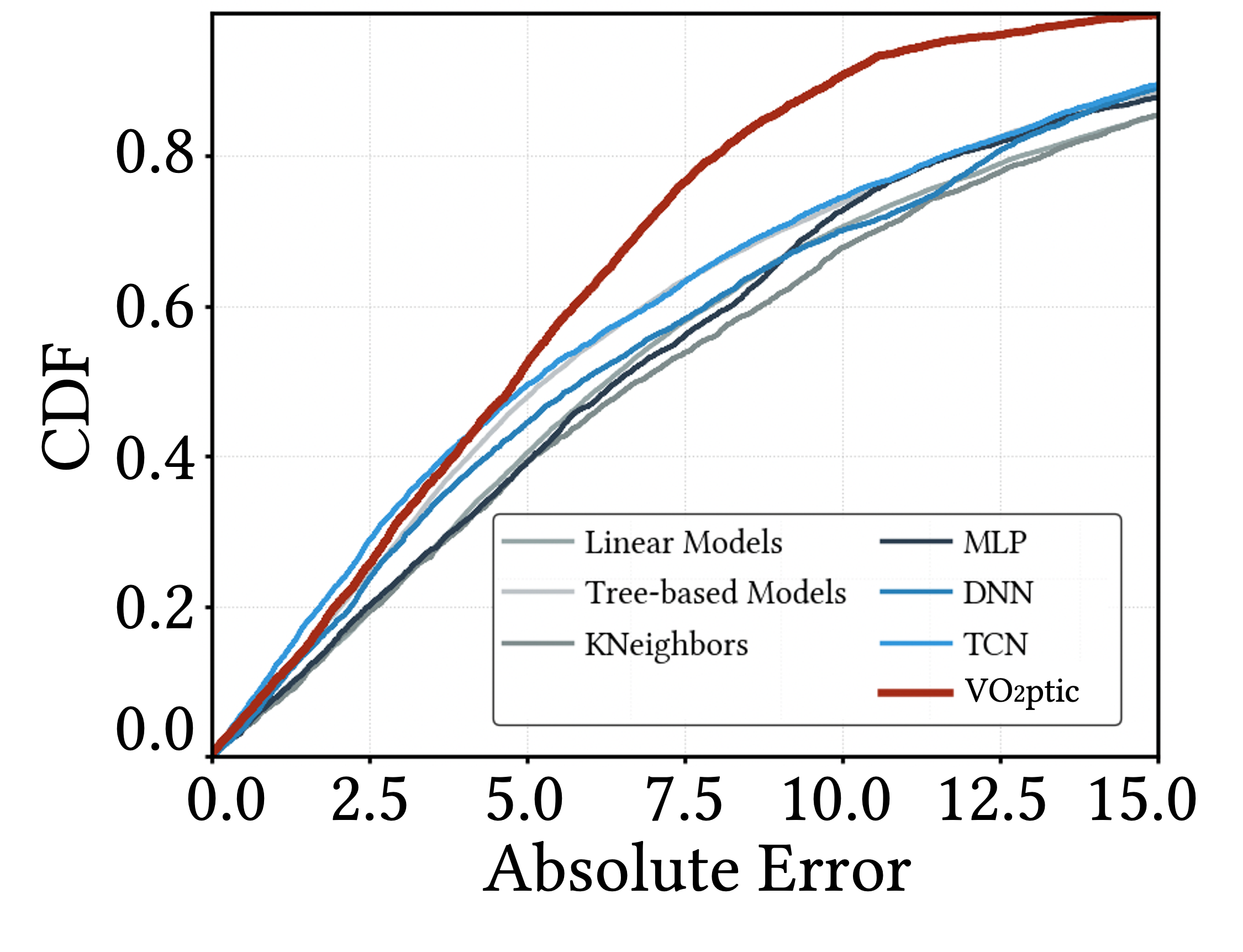}
        \vspace{-0.55cm}
        \caption{CDF comp.}
        \label{overall_cdf}
    \end{minipage}
    \begin{minipage}[t]{0.24\textwidth}
        \centering
        \includegraphics[width=0.92\textwidth]{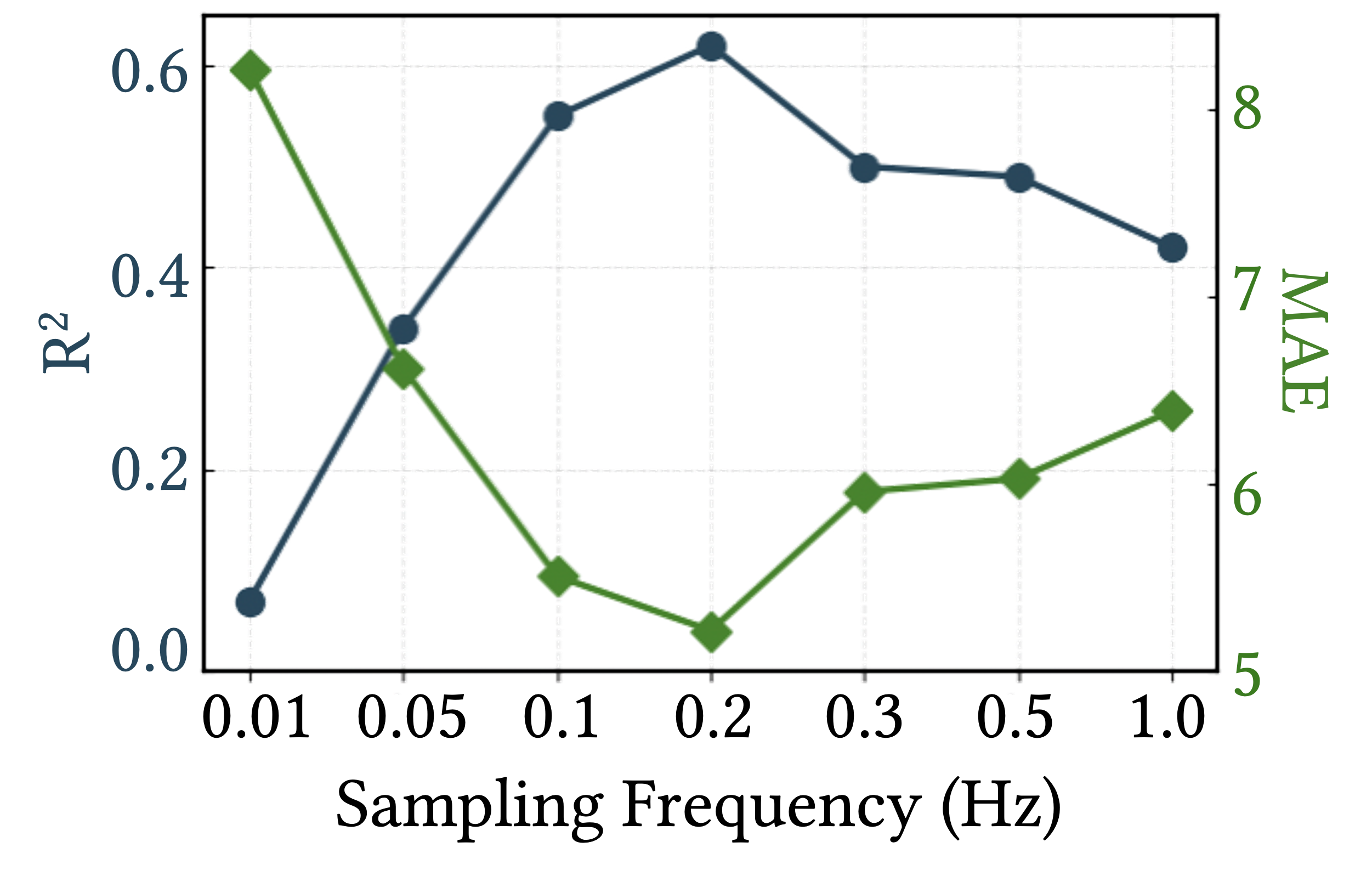}
        \vspace{-0.55cm}
        \caption{Impact of samp. rate}
        \label{sampling rate}
    \end{minipage}
    \vspace{-0.62cm}
\end{figure}

We further perform signal-level statistical analysis over all optical channels used to construct ratio-based features. For each of the three wrist-displacement directions, three wrist-rotation axes, and four device-displacement locations, we quantify both the relative change ($RC=|\mu_c-\mu_{\mathrm{ref}}|/|\mu_{\mathrm{ref}}|\times 100\%$) with respect to the corre-sponding static/original reference and the normalized interquartile range ($nIQR=\left[Q_{75}(x_c)-Q_{25}(x_c)\right]/|\operatorname{median}(x_c)|\times 100\%$) within each condition.
\(\mu_c\) and \(\mu_{\mathrm{ref}}\) denote the median signal levels under the evaluated condition and its corresponding reference condition. \(x_c\) denotes the signal time series collected under condition \(c\). \(Q_{25}(x_c)\) and \(Q_{75}(x_c)\) denote the 25$^{\mathrm{th}}$ and 75$^{\mathrm{th}}$ percentiles of \(x_c\).
RC characterizes the systematic shift of the signal level under a sensing perturbation, whereas nIQR characterizes the relative within-condition dispersion while reducing sensitivity to isolated extreme samples.

As summarized in Tables 2-4, averaging across the evaluated directions or positions, the ratio-based features reduce RC from 1.80\% to 0.38\% under wrist displacement, from 13.02\% to 1.97\% under wrist rotation, and from 8.99\% to 0.06\% under device displacement, corresponding to reductions of 78.9\%, 84.9\%, and 99.3\%, respectively. The corresponding nIQR decreases from 2.25\% to 1.45\%, from 6.95\% to 3.79\%, and from 0.44\% to 0.26\%, representing reductions of 35.6\%, 45.5\%, and 40.9\%. The improvement becomes more pronounced under wrist rotation than wrist displacement. This is consistent with rotation introducing larger changes in sensor-skin contact geometry and optical coupling, which is reflected by the larger raw reading variation. Device displacement produces the strongest reduction in RC, suggesting that ratio-based normalization is particularly effective at suppressing the large absolute level shifts introduced when the sensor samples different nearby tissue locations. Over- all, these controlled experiments demonstrate that the ratio-based features provide a substantially more stable optical representation than the raw readings under wrist motion and device displacement.

\vspace{-0.2cm}

\subsubsection{Impact of SVR-based Initial $VO_2$ Estimation}
In this part, we demonstrate the SVR-based model is necessary for initial V$\mathrm{O_2}$ estimation and performs better than other estimators. We first remove the SVR-based module, where only the Resformer is used with PD responses as input. Then, we change the SVR-based module to other estimators connected with Resformer, namely linear models, tree-based models, KNN, and MLP. As shown in Fig.\ref{Ablation_SVR_bar} and Fig.\ref{Ablation_SVR_cdf}, VO$_2$ptic with SVR-based initial V$\mathrm{O_2}$ estimator achieves higher $R^2$ and lower MAE than other baselines, which shows that the SVR- based structure can better handle the complex nonlinear mapping between these high-dimensional features and $\text{VO}_2$ levels.

\vspace{-0.2cm}

\subsubsection{Impact of Resformer-based Temporal Residual Correction}
Then, we compare the residual correction performance by remov-ing the Resformer and replacing it with four alternative structures, namely 1D-CNN, GRU, LSTM, and MLP. Fig.\ref{Ablation_transformer_bar} and Fig.\ref{Ablation_transformer_cdf} show that VO$_2$ptic with Resformer achieves higher $R^2$ and lower MAE.
Com-pared to estimating initial $\text{VO}_2$ values only, the performance gain for the residual learning is less pronounced. The result suggests that the VO$_2$ residuals contain temporal dependencies that Resformer captures more effectively through its multi-head attention mechanism than the alternative models.

\vspace{-0.3cm}

\subsection{Micro-benchmark}

\vspace{-0.1cm}
\subsubsection{Impact of Sampling Rate}
We evaluate VO$_2$ptic under different multispectral sampling rates by adjusting the cycling period of the LED array.
As shown in Fig.\ref{sampling rate}, when the sampling rate increases from 0.01Hz to 1Hz, the $R^2$ of VO$_2$ptic increases from 0.07 to 0.62 and then decreases to 0.42, while the MAE decreases from 8.21 mL/kg/min to 5.22 mL/kg/min and then increases to 6.39 mL/kg/min. The highest $R^2$ and lowest MAE both appear at 0.2Hz.

At low sampling rates, acquiring a complete data point across all wavelengths can take up to 100s, when the subject's physiological state may have significantly shifted. Thus, the collected signals provide insufficient temporal resolution to track changes in exercise intensity. Furthermore, low sampling rates extend the temporal coverage of the Resformer window while providing fewer observations of physiological transitions, limiting effective temporal pattern capture.
At high sampling rates, the interval between adjacent LED illuminations becomes too short for the sensing response to fully stabilize, which can degrade signal quality and model performance.
\vspace{-0.5cm}

\subsubsection{Impact of Kernel Selection of SVR-based model}
\begin{figure*}[h]
    \begin{minipage}[t]{0.24\textwidth}
        \centering
        \includegraphics[width=0.92\textwidth]{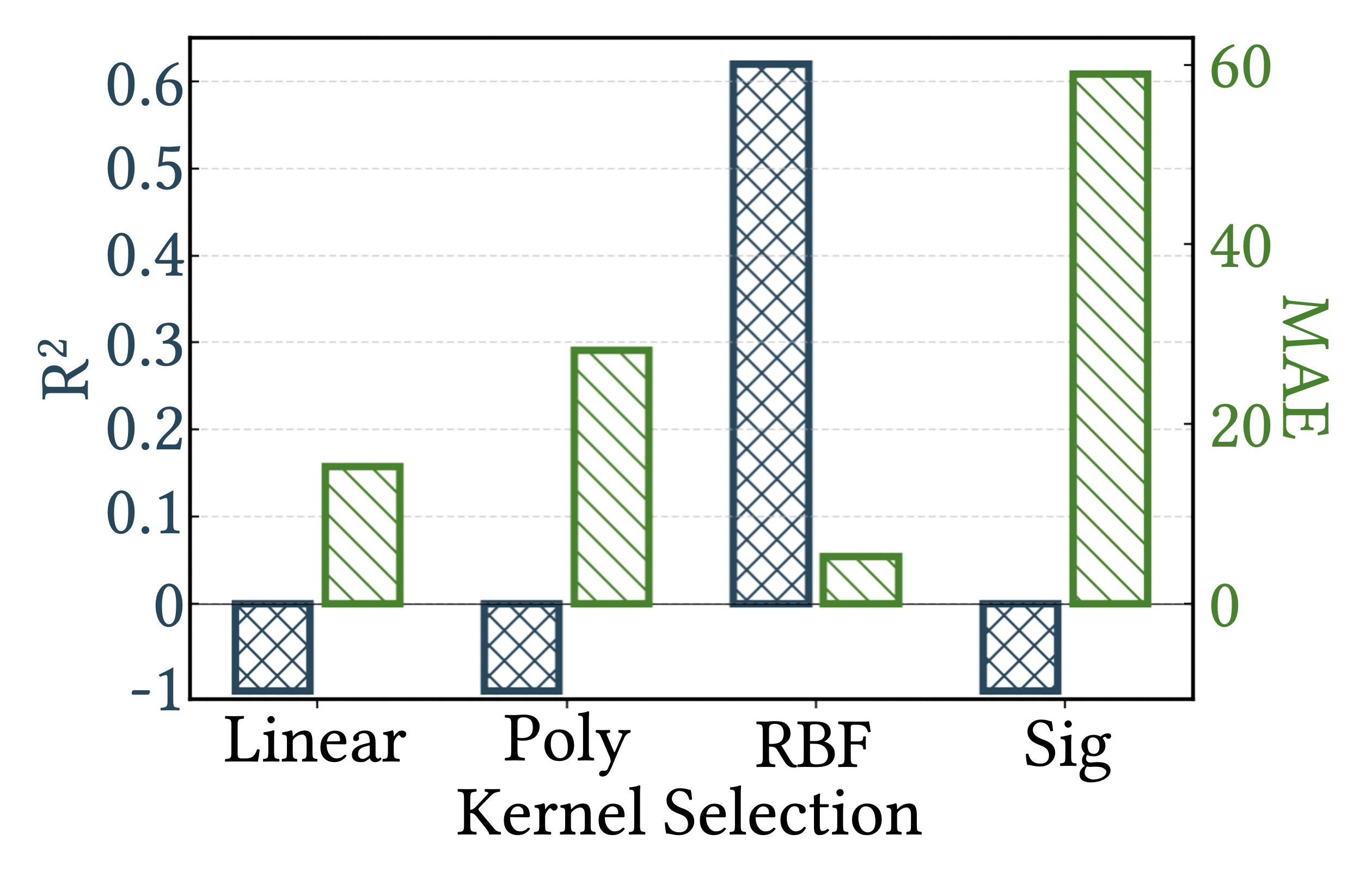}
        \vspace{-0.52cm}
        \caption{Impact of kernel}
        \label{kernel}
    \end{minipage}
    \hspace{0.1em}
    \begin{minipage}[t]{0.24\textwidth}
        \centering
        \includegraphics[width=0.92\textwidth]{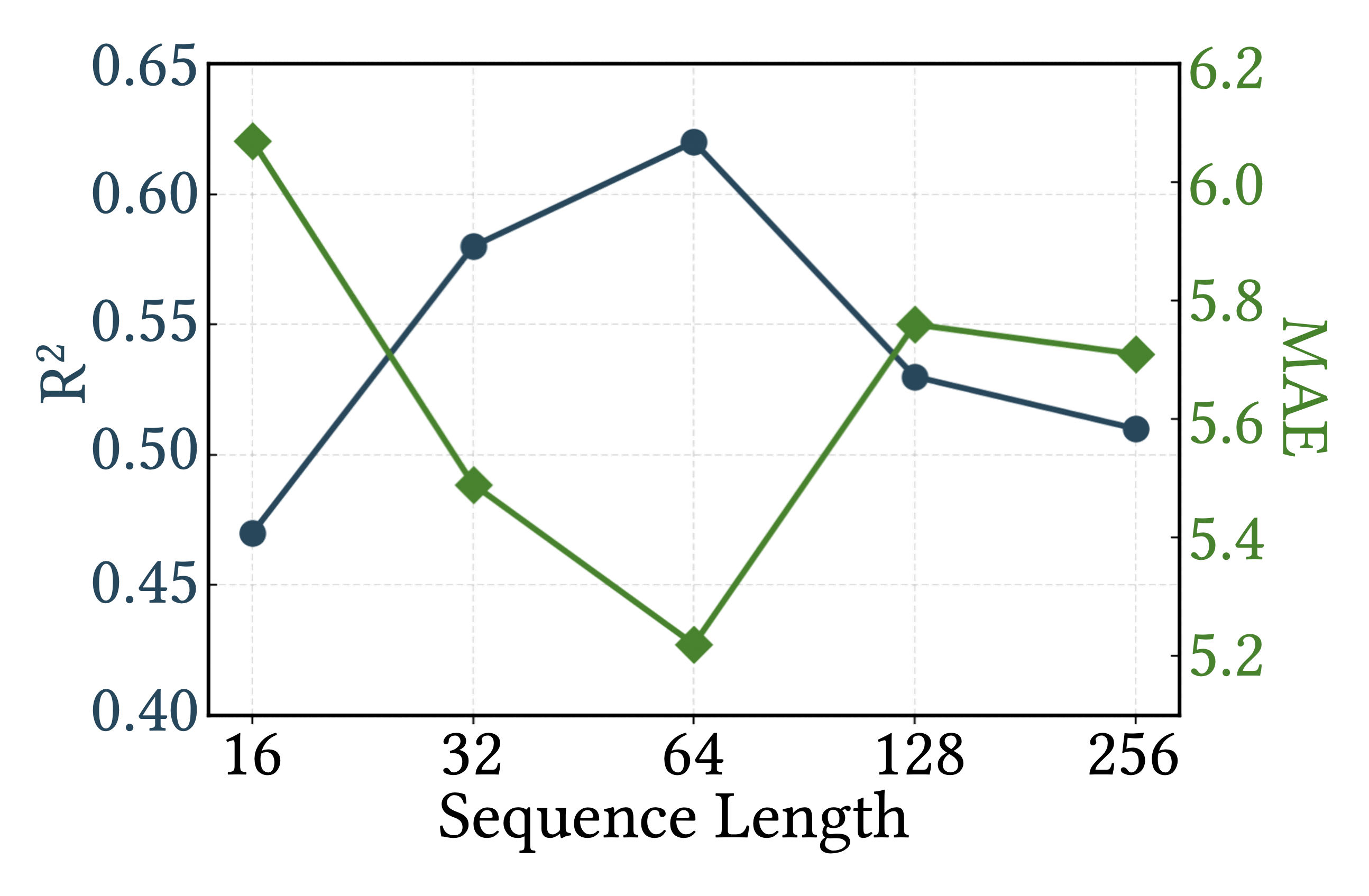}
        \vspace{-0.52cm}
        \caption{Impact of seq. len.}
        \label{seq_len}
    \end{minipage}
    \hspace{0.1em}
    \begin{minipage}[t]{0.24\textwidth}
        \centering
        \includegraphics[width=0.92\textwidth]{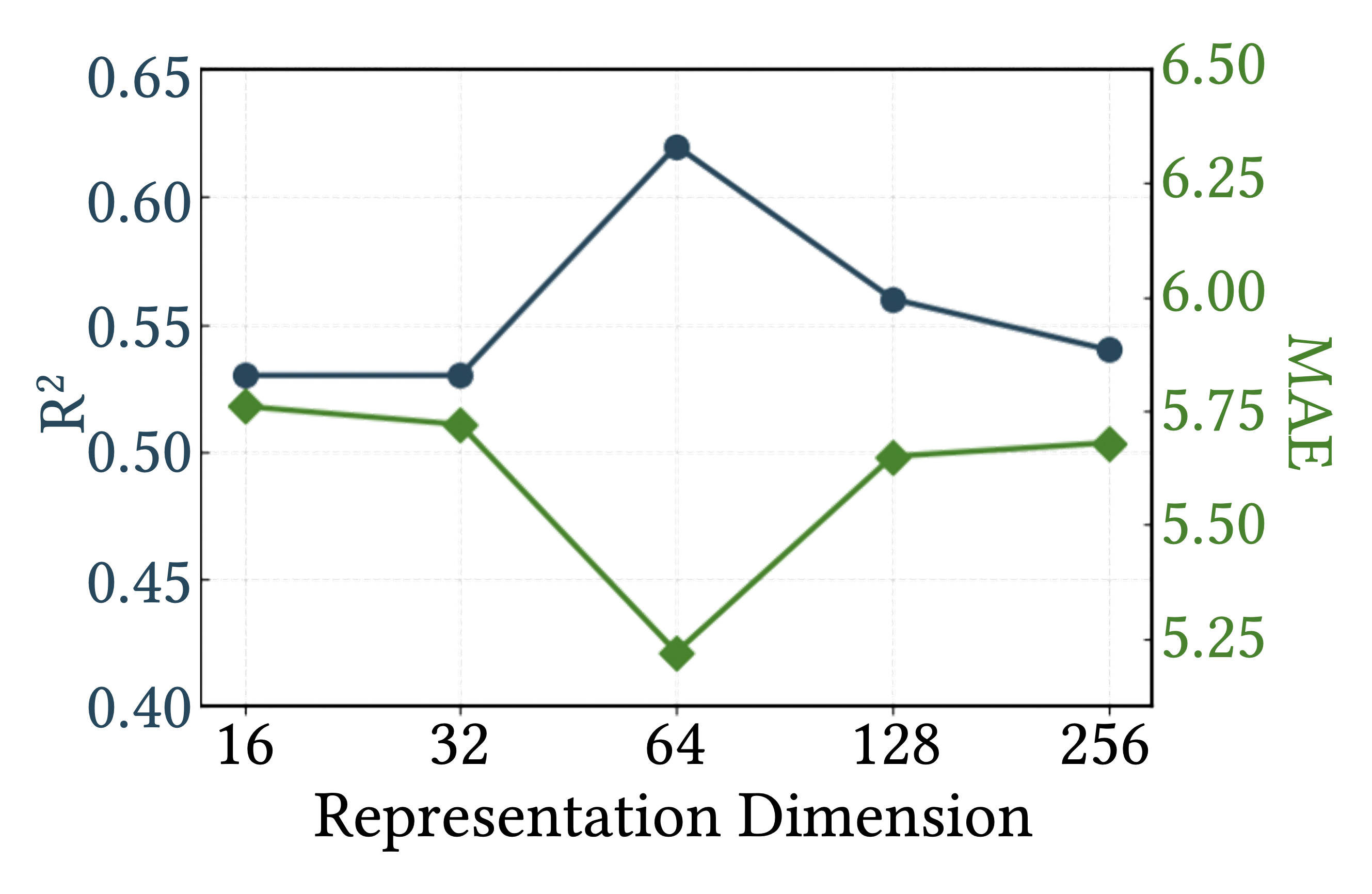}
        \vspace{-0.52cm}
        \caption{Impact of RD}
        \label{RD}
    \end{minipage}
    \hspace{0.1em}
    \begin{minipage}[t]{0.24\textwidth}
        \centering
        \includegraphics[width=0.92\textwidth]{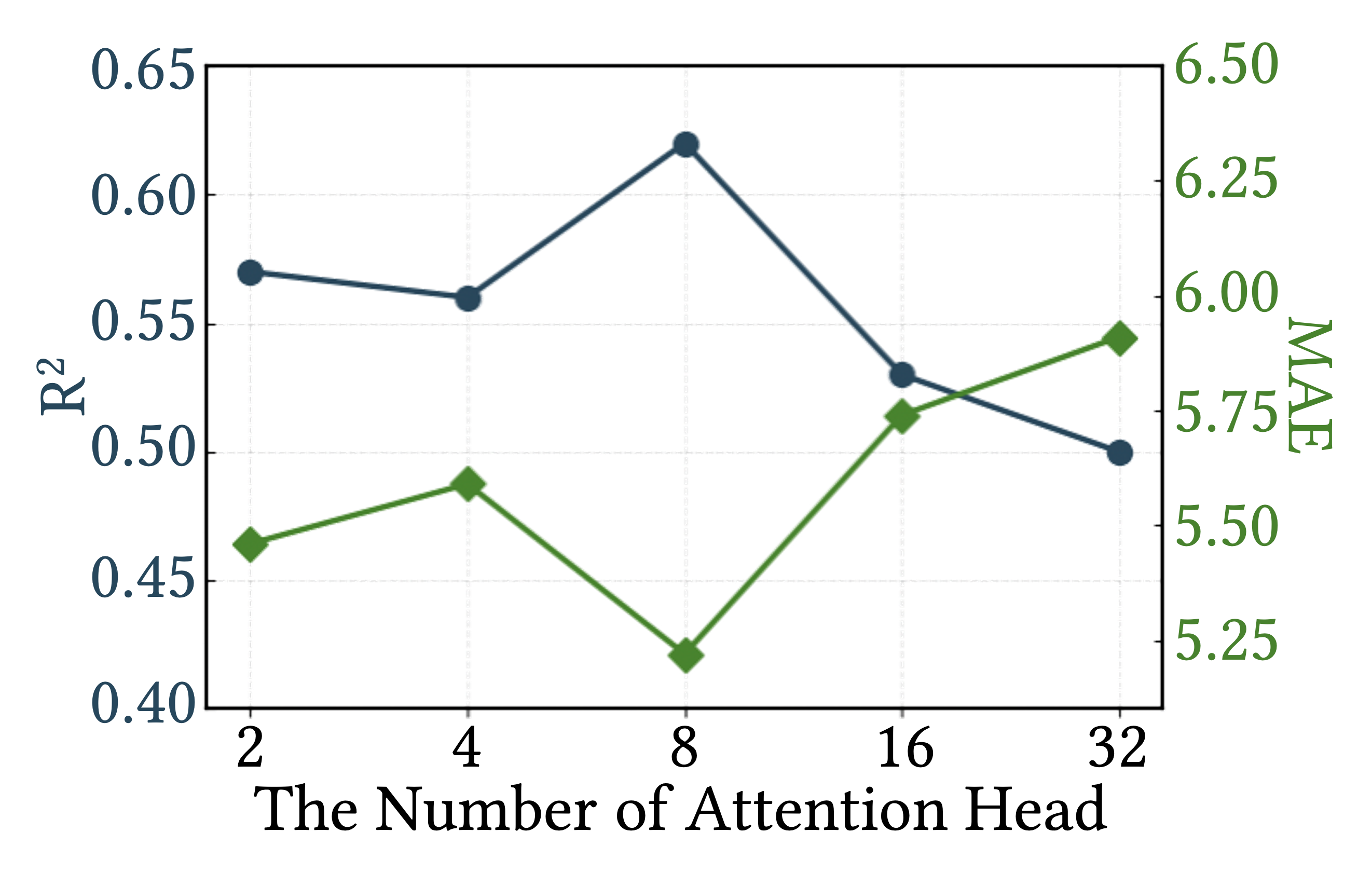}
        \vspace{-0.52cm}
        \caption{Impact of \# of heads}
        \label{headnum}
    \end{minipage}
    \vspace{-0.5cm}
\end{figure*}

We then evaluate four kernel functions for the SVR-based model, namely linear, polynomial, RBF, and sigmoid kernels.
Fig.\ref{kernel} shows that the RBF kernel is the only one capable of effectively fitting the data,
while the other three yield negative $R^2$. This suggests a highly nonlinear and non-monotonic relationship between the multispectral optical features and $\text{VO}_2$.
Firstly, the RBF kernel maps the multispectral features into an infinite-dimensional feature space implicitly, pro-viding greater representation capacity than the polynomial kernel for modeling complex optical patterns associated with changing physiological and metabolic states.
Second, it evaluates similarity based on the distance between input features and support vectors, allowing $\text{VO}_2$ estimation to rely more strongly on training samples with similar multispectral physiological patterns.
\vspace{-0.1cm}

\vspace{-0.15cm}

\subsubsection{Impact of Sequence Length}
To examine whether the performance gain of Resformer comes from learning the residual representations rather than simply using longer temporal context from initial $\text{VO}_2$ estimates and multispectral features, we vary the sequence length from 16 to 256. As shown in Fig.\ref{seq_len}, the performance is not positively related to the sequence length.
The highest $R^2$ and lowest MAE appear at a sequence length of 64. Longer sequences increase computational cost and may incorporate more irrelevant temporal information. Moreover, under a fixed dataset size, longer sequences reduce the number of training samples, which may limit the diversity of temporal patterns observed during training and weaken generalization across exercise intensities.
Thus, longer sequences do not always yield lower estimation errors for VO$_2$ptic.

\vspace{-0.25cm}

\subsubsection{Impact of Representation Dimension}
Since Resformer generates high-dimensional representations during residual learning, we evaluate its representation dimension (RD) to balance model capacity and computational complexity.
Multiple dimensions from 16 to 256 are evaluated, with the results shown in Fig.\ref{RD}.
The highest $R^2$ and lowest MAE both appear at 64.
When RD is low, an information bottleneck limits the model's ability to project spectral features into a sufficiently expressive latent space. This limitation hinders the Resformer's ability to capture temporal patterns in the $\text{VO}_2$ residuals.
When RD is high, the excessive model capacity may cause Resformer to overfit stochastic noise in the optical signals rather than the underlying $\text{VO}_2$ residual trends.
However, the change of model performance is slight, which shows that the representation dimension is a secondary influencing factor.
\vspace{-0.25cm}

\subsubsection{Impact of Attention Head}

\begin{figure}[t]
\centering
\hspace*{-0.3cm}
    \includegraphics[width=0.43\textwidth]{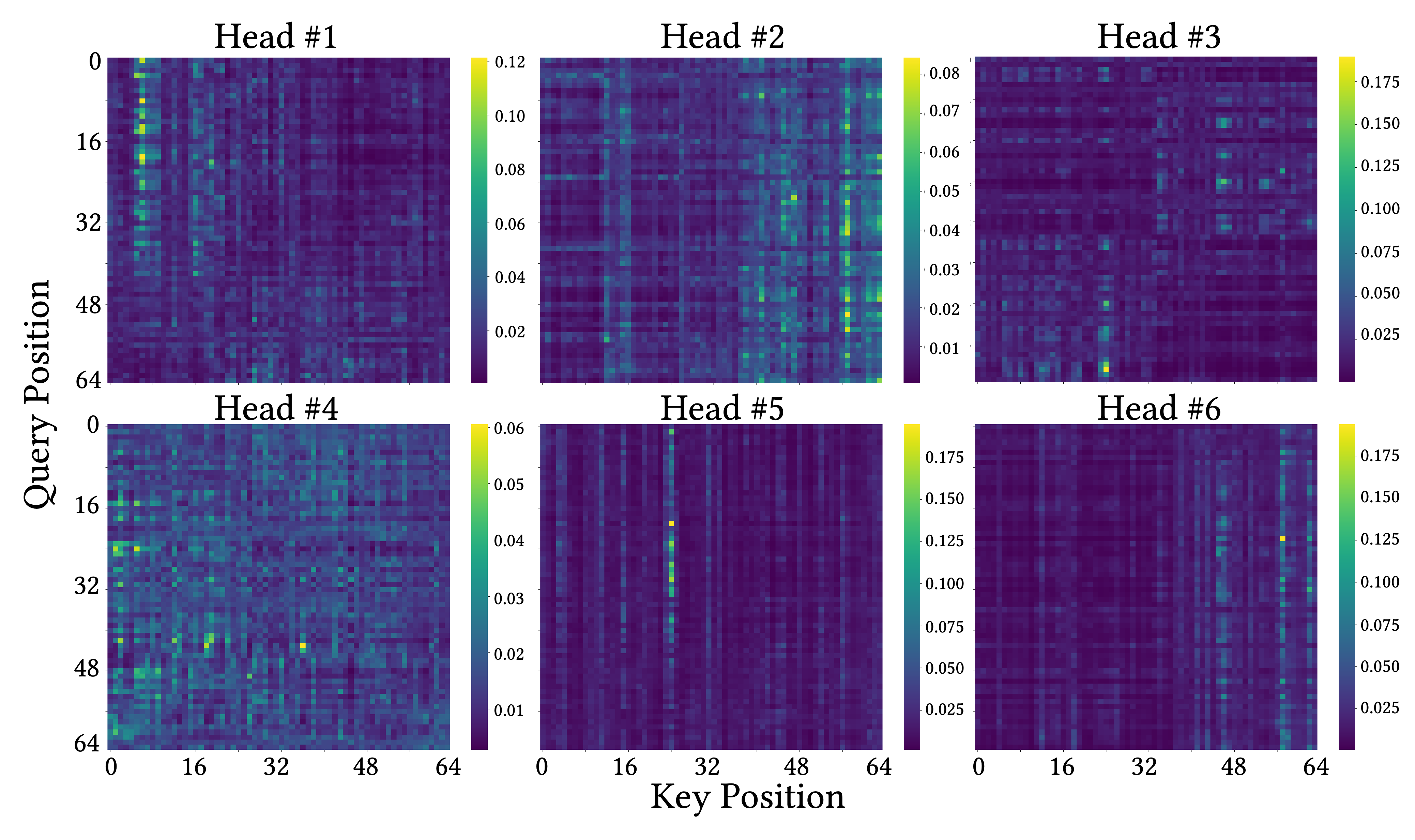}
    \vspace{-0.5cm}
    \caption{Attention map of representative heads.}
    \label{attn_map}
    \vspace{-0.6cm}
\end{figure}

We further study the impact of attention heads by varying their number from 2 to 32 to examine how different heads capture temporal patterns, with the results shown in Fig.\ref{headnum}.
The highest $R^2$ and lowest MAE both appear at 8 heads. Too few heads may limit the diversity of temporal patterns captured in parallel, whereas too many heads reduce the representation dimension of each head and may limit its ability to capture meaningful temporal patterns.

We further visualize the attention map of each head (Fig.\ref{attn_map}).
Heads 1 and 2 exhibit broad vertical strip patterns, emphasizing extended historical intervals that may help capture slower metabolic dynamics and relatively stable $\text{VO}_2$ trends.
Head 3 displays a local diagonal pattern, emphasizing the current time step and neighboring frames, which may support modeling short-term changes in the $\text{VO}_2$ residuals during physiological transitions.
Head 4 presents a diffuse pattern that distributes attention across a broader temporal context, potentially helping reduce excessive sensitivity to local fluctuations.
Heads 5 and 6 exhibit narrower vertical strips concentrated on brief temporal intervals, which may facilitate the detection of localized changes associated with exercise-state transitions.
Together, these complementary attention patterns suggest that different heads capture temporal dependencies at different scales, supporting Resformer-based temporal residual correction.

\vspace{-0.2cm}

\subsubsection{Edge-side Computational Overhead}

Different from client-side multispectral sensing, the VO$_2$ptic inference pipeline runs on an edge-side computing platform. Table~\ref{efficiency comparison} compares model size, latency, CPU occupation, and memory usage, measured on an Apple M2 MacBook Air using a single CPU core. The benchmark excludes sensing acquisition and Resformer context accumulation; latency is measured after all required inputs are available and averaged over 2000 runs after warm-up.
Despite the modest latency and model-size overhead of the two-phase pipeline, VO$_2$ptic uses less than half the CPU resources of TCN and DNN and less memory than most baselines. Its computational latency is substantially shorter than the multispectral acquisition interval, indicating that the overall temporal response is dominated by sensing acquisition and Resformer context accumulation rather than model execution.

\vspace{-0.2cm}

\section{Discussion \& Limitations}
    \label{Discussion}
    The current analytical model provides the physiological and optical basis for constructing the multispectral representations but does not directly recover systemic physiological quantities such as cardiac output or $\text{VO}_2$. The mapping from these optical representations to systemic $\text{VO}_2$ is learned through the two-phase data-driven framework. Future work will investigate tighter integration between physiological modeling and data-driven estimation.

Moreover, Resformer targets temporal residual patterns in the initial SVR estimates that pointwise estimation cannot capture. Since this residual-learning stage depends on how the residual targets are constructed, we evaluated the subject-level out-of-fold construction, which achieved an $R^2$ of 0.45 and an MAE of 6.37~mL/kg/min while introducing inconsistent residual references across training subjects.
Thus, we retain the single-SVR residual construction for its better performance and consistent residual reference.

\setcounter{table}{4}
\begin{table}
\caption{Computation efficiency comparison.}
\vspace{-0.4cm}
\setlength{\tabcolsep}{1mm}
\renewcommand{\arraystretch}{0.1}{
\begin{tabular}{C{1.6cm}|C{1.2cm}C{1.7cm}C{1.1cm}C{1.8cm}}
\toprule[1pt]
Model & Size(MB) & Latency(ms) & CPU(\%) & Memory(MB) \\
\midrule[0.5pt]
VO$_2$ptic & 21.9 & 1.51 & 13.1 & 237.0 \\
\midrule[0.5pt]
TCN & 0.70 & 1.07 & 37.8 & 827.2\\
\midrule[0.5pt]
DNN & 0.39 & 0.46 & 47.4 & 718.0\\
\midrule[0.5pt]
MLP & 9.43 & 3.89 & 12.3 & 413.5\\
\midrule[0.5pt]
KNN & 10.2 & 4.24 & 12.2 & 414.2 \\
\midrule[0.5pt]
Tree-based & 8.86 & 3.77 & 10.9 & 484.9  \\
\midrule[0.5pt]
Linear & 22.06 & 0.30 & 11.9 & 430.8 \\
\bottomrule[1pt]
\end{tabular}
\label{efficiency comparison}}
\vspace{-0.6cm}
\end{table}

The study of VO$_2$ptic is also constrained by an N=11 participant group and a demographically imbalanced cohort, requiring validation with a larger and more diverse population. The configuration analysis further reveals trade-offs among estimation performance, sensing complexity, and power, with broader spectral coverage favoring accuracy and reduced configurations lowering wearable overhead. The employed wavelengths are confined to the visible and infrared ranges without UV exposure. Several red and IR wavelengths overlap with those commonly used for photobiomodulation~\cite{maghfour2024photobiomodulation}. But long-term recalibration requirements and the safety of prolonged optical exposure under the specific irradiance and usage conditions of VO$_2$ptic still require further systematic investigation.

Finally, the current validation is limited to controlled cycling, wrist placement, and controlled sensing perturbations and does not constitute extensive real-world validation of VO$_2$ptic as a wearable system. Although prior physiological evidence supports the plausibility of cross-activity transfer and our controlled tests show that the proposed features suppress motion- and displacement-induced optical variations, further evaluation is required across activities, sensing conditions, prolonged use, and body sites. VO$_2$ptic is thus intended for tracking VO$_2$ dynamics where prolonged use of mask-based metabolic analyzers is impractical, while clinical monitoring remains a potential application rather than a validated capability.

\vspace{-0.2cm}

\section{Conclusion}
    \label{Conclusion}
    In this paper, we propose VO$_2$ptic, the first low-cost, wearable, and continuous $\text{VO}_2$ monitoring system that integrates multispectral optical sensing with low-frequency sampling.
We first establish a physics-informed feature extraction framework based on the Modified Beer-Lambert Law to construct physiologically relevant multispectral representations.
We then design a two-phase prediction model that combines an SVR-based instantaneous pointwise estimation with a Resformer-based temporal residual correction.
The system was implemented on a 17-LED multispectral wearable device and evaluated through an incremental cycling protocol under an LOSOCV framework. Experimental results show that VO$_2$ptic achieves an MAE of 5.22 mL/kg/min and $R^2$ of 0.62.

\section{Acknowledgement}
    \label{Acknowledgement}
    We express our gratitude to our shepherd and all the anonymous reviewers for constructive comments and feedback in improving this work. We thank Timothy Torres for helping measure sensing power consumption. This research was supported by the University of Virginia’s Wallace H. Coulter Center for Translational Research.

\bibliographystyle{unsrtnat}
\bibliography{ref}

\end{document}